\documentclass[
aip,
jcp,
reprint,
amsmath,
amssymb
]{revtex4-2}

\usepackage{quantum-chemistry-bonn}
\acsetup{patch/longtable=false}
\usepackage[main=english]{babel}
\makeatletter
\let\l@en\l@english

\let\l@eng\l@english

\let\l@fr\l@english

\makeatother
\usepackage{graphicx}
\usepackage{ragged2e}
\usepackage[labelfont=bf,justification=Justified]{caption}
\usepackage{subcaption}
\usepackage{multirow}
\usepackage[utf8]{inputenc}
\usepackage[T1]{fontenc}
\usepackage{todonotes}
\setuptodonotes{size=\footnotesize}

\usepackage[version=4]{mhchem}
\usepackage{physics}
\usepackage{booktabs}
\usepackage{bm}
\usepackage{mathtools}
\usepackage{etoolbox}
\usepackage{hyperref}

\usepackage{longtable}
\makeatletter
\newdimen\lsp@pw \newdimen\lsp@ph
\AtBeginDocument{\global\lsp@pw=\pdfpagewidth \global\lsp@ph=\pdfpageheight}
\AddToHook{shipout/before}{%
  \ifdim\wd\ShipoutBox>\dimexpr\lsp@pw-20pt\relax
    \global\pdfpagewidth=\lsp@ph \global\pdfpageheight=\lsp@pw
  \else
    \global\pdfpagewidth=\lsp@pw \global\pdfpageheight=\lsp@ph
  \fi}

\makeatother
\makeatletter
\AddToHook{package/ltcaption/before}{%
  \expandafter\let\expandafter\revtex@longtablestar\csname longtable*\endcsname
  \expandafter\let\expandafter\revtex@endlongtablestar\csname endlongtable*\endcsname
  \expandafter\let\csname longtable*\endcsname\@undefined
  \expandafter\let\csname endlongtable*\endcsname\@undefined}
\AddToHook{package/ltcaption/after}{%
  \expandafter\let\csname longtable*\endcsname\revtex@longtablestar
  \expandafter\let\csname endlongtable*\endcsname\revtex@endlongtablestar}
\makeatother

\newcommand{\vect}[1]{\mathbf{#1}}
\newcommand{\mat}[1]{\mathbf{#1}}

\newcommand{\vectb}{\vect{b}}
\newcommand{\vectc}{\vect{c}}
\newcommand{\vectd}{\vect{d}}
\newcommand{\vecte}{\vect{e}}
\newcommand{\vectj}{\vect{j}}
\newcommand{\vectk}{\vect{k}}
\newcommand{\vectr}{\vect{r}}
\newcommand{\vectt}{\vect{t}}
\newcommand{\vectv}{\vect{v}}

\newcommand{\vectz}{\vect{z}}

\newcommand{\matA}{\mat{A}}

\newcommand{\matJ}{\mat{J}}

\newcommand{\T}{\mathsf{T}}
\DeclareSIUnit{\bohr}{a_0}
\DeclareSIUnit{\rydberg}{Ry}

\DeclareSIUnit{\hartree}{E\textsubscript{h}}

\DeclareAcronym{esp}{short={ESP},long=Electrostatic Potential}
\DeclareAcronym{ao}{short={AO},long=Atomic Orbital}
\DeclareAcronym{dft}{short={DFT},long=Density Functional Theory}
\DeclareAcronym{hf}{short={HF},long=Hartree--Fock}
\DeclareAcronym{scf}{short={SCF},long=Self-Consistent Field}
\DeclareAcronym{lda}{short={LDA},long=Local Density Approximation}
\DeclareAcronym{gga}{short={GGA},long=Generalized Gradient Approximation}
\DeclareAcronym{ecp}{short={ECP},long=Effective Core Potential}
\DeclareAcronym{pme}{short={PME},long=Particle-Mesh Ewald}
\DeclareAcronym{p3m}{short={P3M},long=Particle-Particle Particle-Mesh}
\DeclareAcronym{fft}{short={FFT},long=Fast Fourier Transform}
\DeclareAcronym{ri}{short={RI},long=Resolution of the Identity}
\DeclareAcronym{rij}{short={RI-J},long=\ac{ri} approximation for the Coulomb matrix}
\DeclareAcronym{marij}{short={MARI-J},long=Multipole-Accelerated RI-J}
\DeclareAcronym{cfmm}{short={CFMM},long=Continuous Fast Multipole Method}
\DeclareAcronym{qctc}{short={QCTC},long=Quantum Chemical Tree Code}
\DeclareAcronym{ftc}{short={FTC},long=Fourier Transform Coulomb}
\DeclareAcronym{gpw}{short={GPW},long=Gaussian and Plane Waves}
\DeclareAcronym{qem}{short={QEM},long=Quantum Ewald Mesh}
\DeclareAcronym{gapw}{short={GAPW},long=Gaussian and Augmented Plane Waves}
\DeclareAcronym{gem}{short={GEM},long=Gaussian Electrostatic Model}
\DeclareAcronym{qmmm}{short={QM/MM},long=Quantum Mechanics/Molecular Mechanics}
\DeclareAcronym{pcg}{short={PCG},long=Preconditioned Conjugate Gradients}
\DeclareAcronym{ft}{short={FT},long=Fourier Transform}
\DeclareAcronym{fsai}{short={FSAI},long=Factorized Sparse Approximate Inverse}
\DeclareAcronym{csr}{short={CSR},long=Compressed Sparse Row}
\DeclareAcronym{xc}{short={XC},long=Exchange--Correlation}
\DeclareAcronym{rms}{short={RMS},long=Root-Mean-Square}
\DeclareAcronym{rmsd}{short={RMSD},long=Root-Mean-Square Deviation}
\DeclareAcronym{mpi}{short={MPI},long=Message Passing Interface}
\DeclareAcronym{numa}{short={NUMA},long=Non-Uniform Memory Access}

\DeclareAcronym{hdme}{short={HDME},long=Hermite-Density Mesh Ewald}
\DeclareAcronym{hdmej}{short={HDME-J},long={Hermite-Density Mesh Ewald J},first-style=short}
\DeclareAcronym{hdmev}{short={HDME-V},long={Hermite-Density Mesh Ewald V},first-style=short}
\DeclareAcronym{rihdme}{short={RI-HDME},long={Resolution of the Identity Hermite-Density Mesh Ewald},first-style=short}
\DeclareAcronym{rihdmej}{short={RI-HDME-J},long={Resolution of the Identity Hermite-Density Mesh Ewald J},first-style=short}
\DeclareAcronym{rihdmev}{short={RI-HDME-V},long={Resolution of the Identity Hermite-Density Mesh Ewald V},first-style=short}

\usepackage{mathptmx}

\newcommand{\papertitle}{Hermite-Density Mesh Ewald I. Fast and Linear-Scaling Electrostatics for Gaussian-Basis Molecular Electronic Structure}

\begin{document}
\setcitestyle{super}

\title[Hermite-Density Mesh Ewald I.]{\papertitle}

\author{Lukas Wittmann}
\affiliation{Mulliken Center for Theoretical Chemistry, Beringstra\ss e 4, 53115 Bonn, Germany.}
\email{wittmann@uni-bonn.de}

\date{\today}

\begin{abstract}
    The construction of the Coulomb matrix is a major cost of quantum chemical computations of large molecules.
    Its exact four-center integral evaluation quickly becomes prohibitively expensive for large systems, making approximate schemes such as density fitting, multipole expansions, or grid-based approximations necessary.
    Inspired by classical \acl{pme}, I present \ac{hdme}, an all-electron approach for molecular electrostatics in Gaussian basis sets.
    The approach splits the Gaussian product densities into short-range parts, evaluated analytically, and smooth parts, evaluated in reciprocal space.
    Using this splitting, I derive and implement the Coulomb matrix from four-center integrals (\ac{hdmej}), its density-fitted variant (\ac{rihdmej}), and the nuclear attraction matrix (\ac{hdmev}), including their analytic nuclear gradients.
    All approaches are available in an open-source library.
    The accuracy is controlled by a single tolerance.
    In tests on 180 structures with up to \num{15136} atoms, the errors of all matrix elements relative to the respective reference integrals are below this tolerance.    
    Geometry optimizations of 70 molecules yield the same results as with the respective reference.
    \ac{hdmej} makes the Coulomb matrix from four-center integrals feasible for very large systems, matching or surpassing the fastest approximate methods tested.
    \ac{rihdmej} is faster than all tested methods above 24 atoms, reaching one to two orders of magnitude speedups over density-fitting and multipole approaches at \num{10000} basis functions.
    Overall, wall time and memory scale linearly up to \num{504000} atoms and four million basis functions, for which one \ac{hdmej} build takes ten minutes on a single compute node.
    With this approach, the Coulomb matrix formation is no longer the bottleneck of non-hybrid \acl{dft}; instead, \acl{xc} integration and diagonalization become time-limiting.
\end{abstract}

\maketitle
\acresetall

\section{Introduction}

In \ac{scf} calculations, the classical electrostatic repulsion between electrons is described by the Coulomb matrix.
Its exact evaluation requires four-center two-electron integrals, whose number formally grows as $\order{N^4}$ with the system size $N$, and still as $\order{N^2}$ with integral screening.\cite{Almlof1982,Haser1989}
In the following, the Coulomb matrix built from these integrals is called the conventional $\matJ$.
For large molecules, this makes the Coulomb matrix a dominant cost of \ac{dft} computations that do not use \ac{hf} exchange.\cite{Stratmann1996,Kussmann2013WIREs}
Therefore, approximations that reduce this cost at the price of a small error are commonly used.
The most widely used approximation is the \ac{rij},\cite{Whitten1973,Baerends1973,Dunlap1979,Vahtras1993,Feyereisen1993,Eichkorn1995,Eichkorn1997,Dunlap2000,Weigend2006} which typically scales $\order{N^2}$ to $\order{N^3}$ with a small prefactor.
However, it introduces an error of the order of \SI{10}{\micro\hartree} per atom\cite{Polly2004,Weigend2006} and requires an auxiliary basis set.
Further improvements can be obtained by, \eg, using local or attenuated-metric density fitting\cite{Manby2001,Polly2004,Jung2005,Sodt2006,Reine2008} or an iterative solution of the fitting equations.\cite{Grajciar2015}
Alternatives are Cholesky decomposition\cite{Beebe1977,Koch2003,Aquilante2007} and tensor hypercontraction approaches.\cite{Hohenstein2012,Lu2015,Hu2017}

Near-linear- and linear-scaling approaches rely on multipoles or grids.
Methods such as the \ac{cfmm},\cite{White1994,White1996} the \ac{qctc},\cite{Challacombe1996,Challacombe1997} \ac{marij},\cite{Sierka2003} and RI-BUPO/J\cite{Neese2025} use a near-field/far-field partition with a multipole far field.
Grid-based approaches such as the \ac{ftc} method\cite{FustiMolnar2002b,FustiMolnar2005} as well as the \ac{gpw} and \ac{gapw} methods\cite{Lippert1997,Lippert1999,Krack2000,VandeVondele2005} evaluate the smooth part of the density on a plane-wave grid.
\Ac{gpw} collocates Gaussians of different widths on a hierarchy of grids.\cite{VandeVondele2005,Li2026GPW}
In \ac{gpw} and \ac{gapw}, the accuracy is controlled by a chosen plane-wave cutoff; sharp densities would require very fine grids.
\ac{gpw} therefore uses pseudopotentials, whereas \ac{gapw} and the \ac{ftc} method treat these densities separately and allow all-electron calculations.\cite{Lippert1999,Krack2000,FustiMolnar2005}
For periodic systems, related methods separate the Coulomb operator into a short-range and long-range part.\cite{Dinh2026,Ye2021}

Classical Ewald summation\cite{Ewald1921} and smooth \ac{pme}\cite{Darden1993,Essmann1995} (closely related to \acl{p3m}\cite{Eastwood1980,HockneyEastwood1988,Deserno1998} and Gaussian split Ewald\cite{Shan2005}) are standard approaches used to describe the long-range electrostatics in molecular dynamics simulations.
\ac{pme} has already been extended to multipoles,\cite{Sagui2004} to Hermite Gaussian densities in the \ac{gem},\cite{Cisneros2005,Cisneros2006,Piquemal2006,Cisneros2009,Duke2019} and to \ac{qmmm} electrostatic embedding.\cite{Nam2005,Giese2016,Pederson2022}
\Ac{gem} evaluates the classical Coulomb interaction of fitted, frozen fragment densities in a force field by splitting the density rather than the Coulomb operator.\cite{Cisneros2006}
Every sharp Hermite Gaussian is replaced by a smooth one with the same multipole moments, and only the difference of the two is treated in real space.
For isolated clusters, the reciprocal-space part uses the truncated Coulomb kernel of the \ac{ftc} method.\cite{FustiMolnar2002b}
\citeauthor{Chang2012}\cite{Chang2012} extended this density split to the four-center Coulomb matrix of molecular \ac{scf} calculations in the \ac{qem} method.
There, the smooth densities are evaluated on the \ac{ftc} grid and the short-range differences with the J-engine for analytic Coulomb integrals.\cite{WhiteHG1996,Shao2000}
To the best of my knowledge, this approach has not been extended to the nuclear attraction matrix, nuclear gradients, or density fitting.

In this work, I develop this density split into a general approach, which I call \ac{hdme}, for the electrostatic part of the Kohn--Sham matrix:
the Coulomb matrix $\mat{J}$ without (\acs{hdmej}) and with density fitting (\acs{rihdmej}), and the nuclear attraction matrix $\mat{V}$ (\acs{hdmev}), together with their analytic nuclear derivatives.
The same matrices are also used in \ac{hf} theory, where the \acs{hdme} approach applies without changes.
As in Refs.~\citenum{Cisneros2006,Chang2012}, the central idea is the splitting of the Gaussian product density itself into short-range and smooth parts.
All interactions involving a short-range part decay rapidly with the distance and are evaluated analytically.
The interaction of the smooth parts is evaluated numerically on regular grids via \acp{fft}.
The present work goes beyond \ac{gem} and \ac{qem} in three respects.
First, the grid evaluation uses particle-mesh techniques, \ie, the sharp products are put on the grid with B-splines and the diffuse products are collocated on several coarser grids.
Second, the nuclear attraction matrix, point charges, and analytic nuclear derivatives are obtained from the same split and the same grids.
Third, the split is carried over to density fitting, where the fitting equations are solved iteratively with the exact Coulomb metric.
The resulting approach has the following advantages:
\begin{enumerate}
    \item \Ac{hdmej} converges to the conventional $\matJ$ without an auxiliary basis set or atom-centered quadrature grid, and \ac{rihdmej} to \ac{rij} with the exact Coulomb metric.
      All thresholds, including the reciprocal-space cutoff of the grids, follow from a single tolerance $\tau$, which controls the largest error of the matrix elements \wrt\ these references.
    \item Only the smooth part of each product density is represented on the grid, so that the grid spacing does not depend on the sharpest basis function.
      Core electrons are treated explicitly, without pseudopotentials or atom-centered augmentation.
    \item Apart from screening, the \ac{hdmej} Coulomb matrix is the exact derivative of the discretized Coulomb energy \wrt\ the density matrix, which yields consistent \ac{scf} energies.
    Analytic nuclear gradients are available for all three methods.
    \item The approach is very efficient and scales linearly with the system size.
    \item Nuclei, point charges (\eg, point-charge embedding or polarizable continuum models), as well as auxiliary functions are treated in the same way.
\end{enumerate}

\section{Theory}

Throughout this work, I use atomic units and assume a real symmetric, spin-summed density matrix $\mat{D}$.
In the following, I recall the Hermite form of the Coulomb matrix (\secref{sec:theory:hermite}), split every product density by its exponent (\secref{sec:theory:split}), and evaluate the smooth part on free-space grids (\secref{sec:theory:mesh}).
The same split yields the nuclear attraction matrix (\secref{sec:theory:nuc}), its density-fitted extension \ac{rihdmej} (\secref{sec:theory:ri}), and analytic nuclear derivatives (\secref{sec:theory:grad}).

\subsection{Coulomb Matrix in the Hermite Basis}\label{sec:theory:hermite}

For \ac{ao} basis functions denoted as $\mu, \nu, \lambda, \sigma$, the Coulomb matrix for a density matrix $\mat{D}$ is given by
\begin{equation}\label{eq:j:def}
    J_{\mu\nu} = \sum_{\lambda\sigma} \left( \mu\nu \middle| \lambda\sigma \right) D_{\sigma \lambda}.
\end{equation}
Each \ac{ao} is a contraction of primitive Gaussians $\phi_a$ with the contraction coefficients $c_a$, $\chi_\mu = \sum_a c_a \phi_a$, making the product of two \acp{ao} a sum of the primitive products
\begin{equation}\label{eq:j:contraction}
    \chi_\mu(\vectr) \chi_\nu(\vectr) = \sum_{ab} c_a c_b \phi_a(\vectr) \phi_b(\vectr).
\end{equation}
Each term of this sum is one primitive product $P$, formed from two primitive Gaussians with exponents $a, b$, centers $\vectr_A, \vectr_B$, and angular momenta $l_a, l_b$.
By the Gaussian product theorem,\cite{Boys1950} it has exponent $\zeta_P = a + b$, center $\vectr_P = \frac{1}{\zeta_P}(a \vectr_A + b \vectr_B)$, and maximum angular momentum $L_P = l_a + l_b$.
The primitive products are represented by Hermite Gaussians,\cite{McMurchie1978,Helgaker2000} which are derivatives of spherical Gaussians \wrt\ their center.
They are denoted by the multi-index $\vectt = (t_x, t_y, t_z)$, where $t_c$ is the order of the derivative along the Cartesian axis $c \in \left\{x, y, z\right\}$ and $\abs{\vectt} = t_x + t_y + t_z$ is the total order.
The unit-normalized Hermite Gaussian of the product $P$ is given as
\begin{equation}\label{eq:j:hermite}
    \Lambda_{P\vectt}(\vectr)
    =
    \left( \frac{\zeta_P}{\pi} \right)^{3/2} \partial_{\vectr_P}^{\vectt} \exp\left( -\zeta_P \norm{\vectr - \vectr_P}^2 \right).
\end{equation}
With the prefactor included in $\Lambda_{P\vectt}$, the monopole function $\Lambda_{P\vect{0}}$ integrates to unity.
As derivatives of a unit-normalized Gaussian \wrt\ its center, the Hermite Gaussians have spherical (traceless) multipole moments that do not depend on the exponent $\zeta_P$, in contrast to Cartesian Gaussians (Supporting Information, Sec.~S1).
The density split of \secref{sec:theory:split} relies on this property.
Expanding every primitive product of \eqref{eq:j:contraction} in Hermite Gaussians yields
\begin{equation}\label{eq:j:expansion}
    \chi_\mu(\vectr) \chi_\nu(\vectr) = \sum_{P\vectt} E_{P\vectt}^{\mu\nu} \Lambda_{P\vectt}(\vectr),
\end{equation}
where the sum runs over the primitive products $P$ of $\chi_\mu$ and $\chi_\nu$ and all multi-indices with $\abs{\vectt} \le L_P$.
Because the Hermite Gaussians are unit-normalized, the McMurchie--Davidson expansion coefficients $E_{P\vectt}^{\mu\nu}$ absorb $(\pi/\zeta_P)^{3/2}$ in addition to the Gaussian product prefactor, the contraction coefficients, and the angular normalization of the \acp{ao} (Supporting Information, Sec.~S1).
The density matrix is first transformed to Hermite coefficients\cite{Ahmadi1995,WhiteHG1996,Shao2000} via
\begin{equation}
    d_{P\vectt}
    =
    \sum_{\mu\nu} E_{P\vectt}^{\mu\nu} D_{\mu\nu}, \label{eq:j:d}
\end{equation}
so that the density reads $\rho(\vectr) = \sum_{P\vectt} d_{P\vectt} \Lambda_{P\vectt}(\vectr)$.
The Coulomb interaction of this density with each Hermite Gaussian gives the Hermite potentials
\begin{equation}
    j_{P\vectt}
    =
    \left( \Lambda_{P\vectt} \middle| \rho \right)
    =
    \sum_{Q\vectt'} \left( \Lambda_{P\vectt} \middle| \Lambda_{Q\vectt'} \right) d_{Q\vectt'}, \label{eq:j:j}
\end{equation}
which are transformed back to the \ac{ao} basis,
\begin{equation}
    J_{\mu\nu}
    =
    \sum_{P\vectt} E_{P\vectt}^{\mu\nu} j_{P\vectt}. \label{eq:j:back}
\end{equation}
The Coulomb integrals between two Hermite Gaussians have a closed-form expression given as
\begin{equation}\label{eq:j:eri}
    \left( \Lambda_{P\vectt} \middle| \Lambda_{Q\vectt'} \right) 
    =
    \partial_{\vectr_P}^{\vectt} \partial_{\vectr_Q}^{\vectt'} \frac{\erf\left( \sqrt{\eta_{PQ}} r_{PQ} \right)}{r_{PQ}},
\end{equation}
with $r_{PQ} = \norm{\vectr_P - \vectr_Q}$ and the reduced exponent $\eta_{PQ} = \frac{\zeta_P \zeta_Q}{\zeta_P + \zeta_Q}$.
The number of significant products grows only linearly with the system size $N$, because the Gaussian product prefactor decays exponentially with the distance of the two centers (Supporting Information, Sec.~S1).\cite{Boys1950}
However, the integrals in \eqref{eq:j:eri} decay only as $1/r_{PQ}$, so that every product interacts with every other one and the double sum in \eqref{eq:j:j} scales as $\order{N^2}$.

\subsection{Gaussian Density Split}\label{sec:theory:split}

\begin{figure*}[htb]
    \centering
    \includegraphics[width=\textwidth]{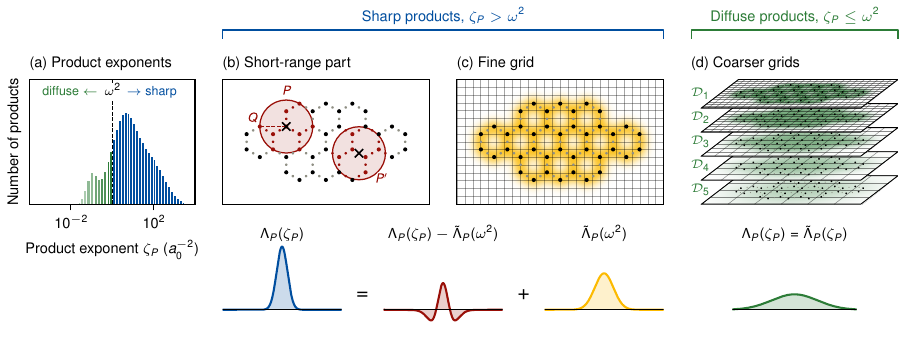}
    \caption{
        Schematic illustration of the Gaussian density split for a planar model molecule.
        Large and small dots mark the centers of one- and two-center products, respectively.
        (a) The primitive products are classified by their exponent into sharp ($\zeta_P > \omega^2$, blue) and diffuse ($\zeta_P \le \omega^2$, green) ones; the distribution shown is illustrative.
        (b) Short-range part: the difference $\Lambda_{P\vectt} - \tilde{\Lambda}_{P\vectt}$ of a sharp product interacts analytically with its partners $Q$ within a finite range, shown for a one-center product $P$ and a two-center product $P'$.
        The circles (red) mark the range for sharp partners.
        (c) The smooth parts $\tilde{\Lambda}_{P\vectt}$ (exponent $\omega^2$, yellow) of all sharp products are put on the fine grid with B-splines.
        (d) Diffuse products are not split and are collocated on coarser grids (green), one for each exponent layer $\mathcal{D}_1$ to $\mathcal{D}_5$.
        The sketches below the panels show one-dimensional cuts through the corresponding $s$-type Gaussians.
    }
    \label{fig:scheme}
\end{figure*}

To separate short- and long-range interactions, the primitive products are classified by their exponent using a range-separation parameter $\omega$, an inverse length of the order of $\SI{1}{\per\bohr}$ (\figref{fig:scheme}a).
Products with $\zeta_P > \omega^2$ are regarded as \textit{sharp}, and all other products as \textit{diffuse}.
For every Hermite Gaussian $\Lambda_{P\vectt}$, I define a smooth component $\tilde{\Lambda}_{P\vectt}$ with the same center and multi-index but with the smooth exponent
\begin{equation}\label{eq:split:exp}
    \tilde{\zeta}_P = \min\left( \zeta_P, \omega^2 \right).
\end{equation}
The tilde denotes quantities that refer to this smooth component.
Each Hermite Gaussian is then split as
\begin{equation}\label{eq:split}
    \Lambda_{P\vectt}
    =
    \underbrace{\left[ \Lambda_{P\vectt} - \tilde{\Lambda}_{P\vectt} \right]}_{\text{Short-range part}}
    +
    \underbrace{\tilde{\Lambda}_{P\vectt}}_{\text{Smooth part}}.
\end{equation}
For a diffuse product, $\tilde{\Lambda}_{P\vectt} = \Lambda_{P\vectt}$ holds, so that the short-range part vanishes and the product is collocated unchanged on coarser grids (\figref{fig:scheme}d).
For a sharp product, the smooth component has the smaller exponent $\omega^2$.
Because the spherical (traceless) multipole moments of a Hermite Gaussian do not depend on its exponent (\secref{sec:theory:hermite}), $\Lambda_{P\vectt}$ and $\tilde{\Lambda}_{P\vectt}$ have the same multipole moments.
Their difference, the short-range part, thus has no long-range field and interacts analytically within a finite range (\figref{fig:scheme}b), whereas the smooth part is evaluated on the fine grid (\figref{fig:scheme}c).

Inserting \eqref{eq:split} for both Hermite Gaussians of the Coulomb integral in \eqref{eq:j:j} gives four terms.
Three contain at least one short-range part and decay rapidly with the distance, and the fourth is the interaction of the two smooth parts.
This yields the exact partition of
\begin{equation}\label{eq:split:partition}
    \left( \Lambda_{P\vectt} \middle| \Lambda_{Q\vectt'} \right) = U^\mathrm{SR}_{P\vectt, Q\vectt'} + \left( \tilde{\Lambda}_{P\vectt} \middle| \tilde{\Lambda}_{Q\vectt'} \right),
\end{equation}
where the short-range kernel $U^\mathrm{SR}$ collects the three short-range terms.
Applying \eqref{eq:j:eri} to both integrals gives its closed form
\begin{equation}\label{eq:split:sr}
    U^\mathrm{SR}_{P\vectt, Q\vectt'} = \partial_{\vectr_P}^{\vectt} \partial_{\vectr_Q}^{\vectt'} \frac{\erf\left( \sqrt{\eta_{PQ}} r_{PQ} \right) - \erf\left( \sqrt{\tilde{\eta}_{PQ}} r_{PQ} \right)}{r_{PQ}},
\end{equation}
where $\tilde{\eta}_{PQ} = \tilde{\zeta}_P \tilde{\zeta}_Q / (\tilde{\zeta}_P + \tilde{\zeta}_Q)$.
The short-range kernel is computed analytically in real space with a McMurchie--Davidson J-engine\cite{WhiteHG1996,Shao2000} (Supporting Information, Sec.~S2), and the smooth--smooth interaction is evaluated on free-space grids (\secref{sec:theory:mesh}).

The short-range part is truncated where it falls below a tolerance $\tau$.
Here and in the following, $\tau$ is the target for the largest error of an element of $\mat{J}$ or $\mat{V}$, measured against the analytic integrals.
It is an energy in atomic units (\si{\hartree}), and its unit is omitted in the following.
With $\tau = 10^{-8}$, for example, no element of $\mat{J}$ should deviate by more than $\SI{e-8}{\hartree}$ from the conventional $\matJ$.
All thresholds of the short-range part and the grids are derived from $\tau$ (Supporting Information, Sec.~S7), so that only this single accuracy parameter has to be chosen.
As with conventional integral screening, the error of the Coulomb energy is extensive.

\begin{figure}[htb]
    \centering
    \includegraphics[width=\columnwidth]{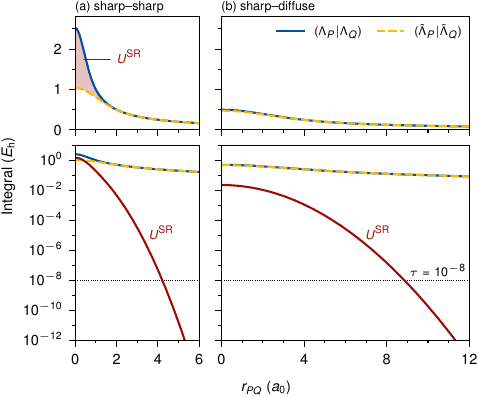}
    \caption{
        Decay of the Coulomb integral of two $s$-type Hermite Gaussians with the distance $r_{PQ}$ for $\omega = \SI{1.3}{\per\bohr}$.
        (a) Two sharp products ($\zeta_P = \zeta_Q = \SI{10}{\per\bohr\squared}$) and (b) a sharp and a diffuse product ($\zeta_P = \SI{10}{\per\bohr\squared}$, $\zeta_Q = \SI{0.2}{\per\bohr\squared}$).
        The upper panels show the full integral (blue) and the smooth--smooth part (yellow) on a linear scale; their difference is the short-range kernel $U^\mathrm{SR}$ (red).
        The lower panels show the same quantities on a logarithmic scale.
        $U^\mathrm{SR}$ falls below the tolerance of $\tau = 10^{-8}$ (dotted line) at $\SI{4.2}{\bohr}$ in (a) and $\SI{8.9}{\bohr}$ in (b).
    }
    \label{fig:kernel}
\end{figure}

The range of the short-range kernel determines the cost of the short-range part.
Because $\tilde{\eta}_{PQ} \le \eta_{PQ}$, the kernel decays with increasing distance as a Gaussian, $\exp(-\tilde{\eta}_{PQ} r_{PQ}^2)$, multiplied by powers of $r_{PQ}$ that extend the range for high angular momenta (Supporting Information, Sec.~S2).
Three types of pairs occur.
(i) For two sharp products, $\tilde{\eta}_{PQ} = \omega^2/2$, so that the range is the same for all such pairs and is set by $\omega$ alone (\figref{fig:kernel}a).
(ii) For a sharp product $P$ and a diffuse product $Q$, $\zeta_Q/2 \le \tilde{\eta}_{PQ} < \zeta_Q$, so that the kernel reaches as far as the diffuse product extends (\figref{fig:kernel}b).
Because this range grows as $\zeta_Q^{-1/2}$, basis sets with diffuse functions enlarge the sharp--diffuse short-range part.
(iii) For two diffuse products, $U^\mathrm{SR}$ vanishes, and the pair is evaluated on the grid only.
Pairs are neglected when their density-weighted contribution falls below a threshold proportional to the tolerance $\tau$ (Supporting Information, Sec.~S2).
Every product therefore has a bounded number of short-range partners, and the cost of the short-range part grows linearly with the system size.
Case (iii) distinguishes the density split from a split of the Coulomb operator,\cite{Dombroski1996,Adamson1996,Gill1996,Adamson1999} which retains a short-range contribution also for pairs of diffuse products.

The choice of $\omega$ balances the cost of the short-range part and of the grids.
A larger $\omega$ shortens the sharp--sharp short-range part (range $\propto 1/\omega$), but refines the fine grid (number of points $\propto \omega^3$) and makes more products diffuse.
The default is $\omega = \SI{1.3}{\per\bohr}$, and $\SI{1.6}{\per\bohr}$ when $g$ or higher functions are present to rebalance the cost of the short-range part and of the grids (\ie, each then takes about half of the build time).

\subsection{Free-Space Grid Evaluation}\label{sec:theory:mesh}

\begin{figure*}[htb]
    \centering
    \includegraphics[width=\textwidth]{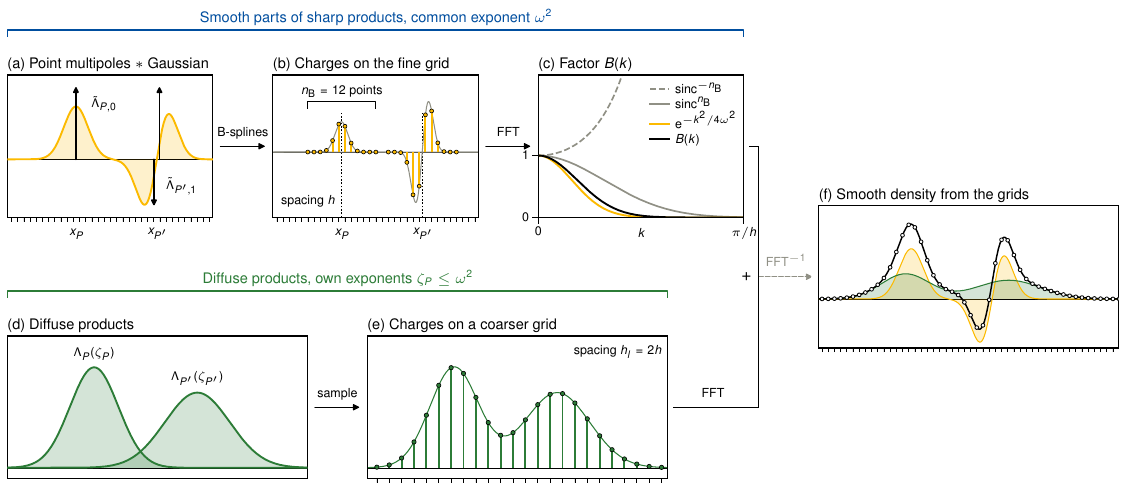}
    \caption{
        One-dimensional illustration of how the smooth density is represented on the grids ($h = 0.36/\omega$, $n_\mathrm{B} = 12$); ticks mark the grid points.
        Top row: (a) smooth parts of sharp products (yellow) with their point multipoles (arrows), (b) B-spline grid charges, and (c) the factor $B(k)$ of \eqref{eq:mesh:deconv}.
        Bottom row: (d) diffuse products and (e) their samples on a coarser grid.
        (f) Back transformation of the sum (circles) and exact smooth density (black line), shown without the Coulomb kernel.
    }
    \label{fig:spread}
\end{figure*}

The \ac{esp} $\tilde{v}(\vectr)$ of the smooth part of the density $\tilde{\rho} = \sum_{P\vectt} d_{P\vectt} \tilde{\Lambda}_{P\vectt}$ is its convolution with the Coulomb kernel $G(\vectr) = \frac{1}{\norm{\vectr}}$.
By the convolution theorem,\cite{Stein1972} this becomes a product in reciprocal space as
\begin{equation}\label{eq:mesh:conv}
    \tilde{v}(\vectr) = \int G(\vectr - \vectr') \tilde{\rho}(\vectr') \dd{\vectr'}
    \quad \Longleftrightarrow \quad
    \hat{\tilde{v}}(\vectk) = \hat{G}(\vectk) \hat{\tilde{\rho}}(\vectk),
\end{equation}
where the hat denotes the \ac{ft}.
One multiplication for every $\vectk$ thus replaces the integral over $\vectr'$ for every point $\vectr$.
Because discrete \acp{ft} are periodic, $G$ is replaced by the box-truncated Coulomb kernel\cite{Hockney1970,Eastwood1979,FustiMolnar2002a,Exl2016}
\begin{equation}\label{eq:mesh:kbox}
    G_\mathrm{box}(\vectr) =
    \begin{cases}
        \frac{1}{\norm{\vectr}}, & \abs{r_c} \le b_c \text{ for all } c, \\
        0, & \text{otherwise},
    \end{cases}
\end{equation}
where the half-width $b_c$ is the extent of the molecule along the Cartesian axis $c \in \{x, y, z\}$ plus a padding for the Gaussian tails.
This kernel equals $1/r$ for all distances occurring within the molecule.
In practice, the sharp edge of \eqref{eq:mesh:kbox} is smoothed with a Gaussian (Supporting Information, Sec.~S3).
To remove the interaction with the periodic images, the grids have the period $2 b_c$ along each axis, \ie, twice the padded extent of the molecule.
The grid volume is thus eight times the padded bounding box of the molecule.
With the axes chosen as the principal axes of the molecule, the grid box follows the molecular shape.

The smooth parts of all sharp products share the exponent $\omega^2$, so that each one can be expressed as a point multipole at its center convolved with the same normalized Gaussian $g_\omega(\vectr) = (\omega^2/\pi)^{3/2} \exp(-\omega^2 \norm{\vectr}^2)$ (\figref{fig:spread}a).
The smooth contribution from the sharp products is given as
\begin{equation}\label{eq:mesh:points}
\begin{aligned}
    {\tilde{\rho}}_{\mathrm{s}}(\vectr)
    =
    \sum_{P\vectt}^\mathrm{sharp} d_{P\vectt} \tilde{\Lambda}_{P\vectt}(\vectr)
    &= \int g_\omega(\vectr - \vectr')   q(\vectr') \dd{\vectr'}, \\
    q(\vectr) &= \sum_{P\vectt}^\mathrm{sharp} d_{P\vectt}   \partial_{\vectr_P}^{\vectt} \delta(\vectr - \vectr_P).
\end{aligned}
\end{equation}
By the convolution theorem, $g_\omega$ is applied as a single multiplication for every $\vectk$, and only the point multipoles $q$ are represented on the fine grid.

Because points cannot be sampled directly on a grid, each one is spread onto the nearest $n_\mathrm{B}$ grid points per axis using cardinal B-splines of order $n_\mathrm{B}$ and their derivatives (\figref{fig:spread}b and Supporting Information, Sec.~S4).\cite{Schoenberg1973,Essmann1995,Sagui2004}
The order satisfies $n_\mathrm{B} \ge L_P + 2$.
The \ac{ft} of the B-spline grid charges, $\hat{q}_\mathrm{B}$, is multiplied by
\begin{equation}\label{eq:mesh:deconv}
    B(\vectk) = \exp\left( -\frac{\norm{\vectk}^2}{4\omega^2} \right) \prod_{c} \mathrm{sinc}^{-n_\mathrm{B}}\left( \frac{k_c h_c}{2} \right),
\end{equation}
where $h_c$ is the grid spacing and $\mathrm{sinc}(x) = \sin(x)/x$, so that $\hat{\tilde{\rho}}_\mathrm{s} = B \hat{q}_\mathrm{B}$ on the grid.
The first factor is the \ac{ft} of $g_\omega$, and the second one cancels the \ac{ft} of the B-splines and thus removes their smearing (\figref{fig:spread}c).\cite{HockneyEastwood1988,Deserno1998}
Because the second factor grows with $\abs{k_c}$, only the modes up to a cutoff $k_\mathrm{max}$ are kept (Supporting Information, Sec.~S4).

Compared with direct Gaussian collocation, spreading point multipoles onto the grid requires fewer grid points per product (12 instead of 20 for the point charge in \figref{fig:spread}b) and no exponential evaluations.
Furthermore, all sharp products that share a center are merged into one source before they are put on the grid.
Because the Gaussian factor of $B(\vectk)$ is the same for every sharp product, the spacing of the fine grid depends on $\omega$ and $\tau$ only and not on the sharpest basis function.
This allows all-electron calculations without pseudopotentials or atom-centered augmentation.

Diffuse products have no common Gaussian factor, but their exponents $\zeta_P \le \omega^2$ allow the use of coarser grids.
They are sorted into up to five exponent layers $\mathcal{D}_l$ ($l = 1, \dots, 5$) and collocated directly as $\tilde{\rho}_{\mathrm{d},l}$ on one grid for each layer (\figref{fig:spread}d and e; Supporting Information, Sec.~S4), similar to the multigrid of \ac{gpw}.\cite{VandeVondele2005,Li2026GPW}
Their \acp{ft} $\hat{\tilde{\rho}}_{\mathrm{d},l}$ are added to $\hat{\tilde{\rho}}_\mathrm{s}$, and the kernel \eqref{eq:mesh:kbox} is applied once as
\begin{equation}\label{eq:mesh:poisson}
    \hat{\tilde{v}}(\vectk) 
    =
    \hat{G}_\mathrm{box}(\vectk) 
    \left[ 
        \hat{\tilde{\rho}}_\mathrm{s}(\vectk) 
        + \sum_{l} \hat{\tilde{\rho}}_{\mathrm{d},l}(\vectk) 
    \right].
\end{equation}
Without the kernel, the term in brackets reproduces the smooth density at the points of the fine grid (\figref{fig:spread}f).
Inserting partition \eqref{eq:split:partition} into \eqref{eq:j:j}, the grid contribution to each Hermite potential $j_{P\vectt}$ is the interaction of its smooth part with the smooth density, $( \tilde{\Lambda}_{P\vectt} | \tilde{\rho} ) = \int \tilde{\Lambda}_{P\vectt}(\vectr) \tilde{v}(\vectr) \dd{\vectr}$.
It is obtained by reversing the steps that put the density on the grids.
For the sharp products, $\hat{\tilde{v}}$ is multiplied by $B(\vectk)$ and transformed back to the fine grid, where the B-splines and their derivatives interpolate it at each center.
For each diffuse layer, the modes of $\hat{\tilde{v}}$ covered by its grid are transformed back, and the potential is integrated numerically with the collocated Gaussians.
Collecting $d_{P\vectt}$ and $j_{P\vectt}$ into vectors $\vectd$ and $\vectj$, the complete Hermite Coulomb operator $\matA$ reads
\begin{equation}\label{eq:operator}
    \vectj = \mat{A} \vectd,
    \quad
    \mat{A} = \mat{U}^\mathrm{SR} + \mat{S}^\dagger \mat{G} \mat{S},
\end{equation}
with the structure factor
\begin{equation}\label{eq:operator:S}
    S_{\vectk, P\vectt} = \hat{\tilde{\Lambda}}_{P\vectt}(\vectk),
\end{equation}
and the kernel matrix
\begin{equation}\label{eq:operator:G}
    G_{\vectk\vectk'} = \delta_{\vectk\vectk'} \hat{G}_\mathrm{box}(\vectk).
\end{equation}
The columns of $\mat{S}$ are the \acp{ft} of the smooth parts as represented on the grids.
Because $\tilde{\rho} = \sum_{P\vectt} d_{P\vectt} \tilde{\Lambda}_{P\vectt}$, $\mat{S}\vectd$ is the \ac{ft} of the smooth density (the term in brackets in \eqref{eq:mesh:poisson}) and $\mat{G}\mat{S}\vectd$ is the right-hand side of \eqref{eq:mesh:poisson}.
The adjoint $\mat{S}^\dagger$ transforms the potential back to the Hermite functions.
The second term of $\mat{A}$ thus contains the smooth--smooth integrals of \eqref{eq:split:partition}, evaluated in reciprocal space.
The normalization of the discrete \acp{ft}, including the factor $1/V_\mathrm{box}$, is given in Supporting Information, Sec.~S3 and S4.

Because $\hat{G}_\mathrm{box}(\vectk)$ is real and even, the kept modes are symmetric under $\vectk \to -\vectk$, and the short-range part is screened symmetrically in $P$ and $Q$ (Supporting Information, Sec.~S2), $\mat{A}$ is real symmetric.
For a fixed set of screened quartets, $\mat{J}$ obtained via \eqref{eq:j:back} is therefore symmetric and the exact derivative of the discretized energy $E_J = \tfrac{1}{2} \vectd^\T \mat{A} \vectd$ \wrt\ $\mat{D}$ at any $\tau$.
Apart from the screening, this approach thus introduces no inconsistency between energy and Kohn--Sham matrix during the \ac{scf}.

One formation of $\matJ$ requires one pair of \acp{fft} for each grid, independent of the number of products.
The short-range part and putting the density on the grids scale as $\order{N}$.
The \acp{fft} scale as $\order{V_\mathrm{box} \log V_\mathrm{box}}$ with the volume $V_\mathrm{box}$ of the grid box, which is $\order{N \log N}$ when the molecule fills the box.

\subsection{Nuclear Attraction and Point Charges}\label{sec:theory:nuc}

The nuclear attraction matrix $\mat{V}$, obtained using the same split and the same grids, is referred to as \ac{hdmev}.
In the Hermite basis, it reads
\begin{equation}\label{eq:nuc:def}
    V_{\mu\nu} = \sum_{P\vectt} E_{P\vectt}^{\mu\nu} v_{P\vectt},
    \quad
    v_{P\vectt} = -\sum_{I} Z_I \left( \Lambda_{P\vectt} \middle| \delta_I \right),
\end{equation}
where $Z_I$ is the charge of nucleus $I$ and $\delta_I(\vectr) = \delta(\vectr - \vectr_I)$ is a point charge at $\vectr_I$.
A point charge is the limit of the monopole function $\Lambda_{Q\vect{0}}$ for $\zeta_Q \to \infty$ and is therefore always sharp.
Its smooth part $g_I$ is the Gaussian $g_\omega$ of \eqref{eq:mesh:points} centered at $\vectr_I$.
In this limit, the partition \eqref{eq:split:partition} holds with $\delta_I$ and $g_I$ in place of $\Lambda_{Q\vectt'}$ and $\tilde{\Lambda}_{Q\vectt'}$, and the short-range kernel $U^\mathrm{SR}_{P\vectt, I}$ follows from \eqref{eq:split:sr} (Supporting Information, Sec.~S2).
Like a sharp product (\secref{sec:theory:split}), each nucleus thus has short-range interactions with the sharp and diffuse products within a finite range, so that the short-range part scales linearly with the system size (Supporting Information, Sec.~S2).

The smooth charges $-Z_I g_I$ are point charges convolved with $g_\omega$.
They are put on the fine grid and multiplied with $B(\vectk)$ in the same way as the sharp products with $\vectt = \vect{0}$.
After the kernel is applied, $\mat{S}^\dagger$ \eqref{eq:operator} transforms the potential back to the Hermite functions.
Collecting $v_{P\vectt}$ and $Z_I$ into vectors $\vectv$ and $\vectz$ yields
\begin{equation}\label{eq:nuc:operator}
    \vectv = -\matA_\mathrm{point} \vectz,
    \quad
    \matA_\mathrm{point} = \mat{U}^\mathrm{SR}_\mathrm{point} + \mat{S}^\dagger \mat{G} \mat{S}_\mathrm{point},
\end{equation}
where $\matA_\mathrm{point}$ is the Hermite--point-charge Coulomb operator, $\mat{U}^\mathrm{SR}_\mathrm{point}$ contains the elements $U^\mathrm{SR}_{P\vectt, I}$, and the columns of $\mat{S}_\mathrm{point}$ are the \acp{ft} of the $g_I$.

$\mat{V}$ does not depend on the density and is built once for each geometry.
Point charges are treated in the same way as the nuclei.
Applying $-\matA_\mathrm{point}^\dagger$ of \eqref{eq:nuc:operator} to $\vectd$ yields by construction the \ac{esp} of the electron density at the point (or Gaussian) charges, as required for polarizable continuum solvation models\cite{Herbert2021,wittmann_Density_2026, ddCOSMO_g, Nottoli2024} and \ac{qmmm} embedding.\cite{Giese2016,Pederson2022}
With \ac{hdmej} and \ac{hdmev}, the complete electrostatic part of the Kohn--Sham matrix, $\mat{V} + \mat{J}$, can be evaluated together.

\subsection{Density-Fitted Coulomb Matrix (RI-HDME-J)}\label{sec:theory:ri}

For larger basis sets (\eg, quadruple-$\zeta$), the four-center short-range quartets with high total angular momenta dominate the cost of \ac{hdmej}.
In \ac{rihdmej}, I therefore combine \ac{hdmej} with \ac{ri} density fitting.\cite{Whitten1973,Dunlap1979,Eichkorn1995,Weigend2006}

\begin{figure}[htb]
    \centering
    \includegraphics[width=\columnwidth]{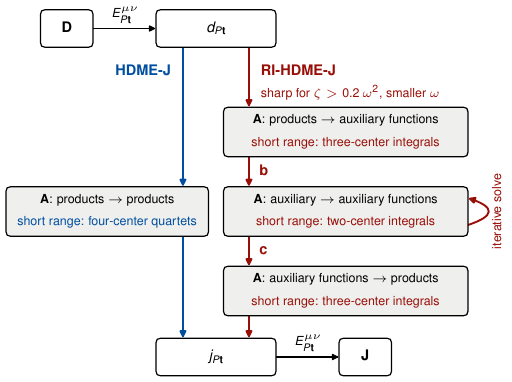}
    \caption{
        \acs{hdmej} and \acs{rihdmej} as applications of the Hermite Coulomb operator $\mat{A} = \mat{U}^\mathrm{SR} + \mat{S}^\dagger \mat{G} \mat{S}$ of \eqref{eq:operator}.
        Both methods transform the density matrix $\mat{D}$ to the Hermite coefficients $d_{P\vectt}$ and the Hermite potentials $j_{P\vectt}$ back to the AO basis.
        \acs{hdmej} (blue) applies $\mat{A}$ between orbital products.
        \acs{rihdmej} (red) uses the same operator form in \eqref{eq:ri:b}--\eqref{eq:ri:j}, with repeated applications of the two-center metric in the iterative solution of \eqref{eq:ri:fit}.
    }
    \label{fig:flow}
\end{figure}

The density is approximated by the auxiliary density $\rho_\mathrm{aux}(\vectr) = \sum_A c_A \chi_A(\vectr)$, expanded in a spherical auxiliary basis $\{\chi_A\}$ with the exact Coulomb metric $\left(\mat{J}_\mathrm{2c}\right)_{AB} = \left( A \middle| B \right)$.
Starting from the Hermite coefficients $d_{P\vectt}$ of \eqref{eq:j:d}, the three steps in \figref{fig:flow} give the Coulomb overlaps $b_A$ with the original density
\begin{equation}\label{eq:ri:b}
    b_A
    =
    \left( A \middle| \rho \right) = \sum_{P\vectt} \left( A \middle| \Lambda_{P\vectt} \right) d_{P\vectt}, 
\end{equation}
the coefficients $\vectc$
\begin{equation}\label{eq:ri:fit}
    \mat{J}_\mathrm{2c} \vectc
    =
    \vectb, 
\end{equation}
and the Hermite potentials $j_{P\vectt}$ of the auxiliary density
\begin{equation}\label{eq:ri:j}
    j_{P\vectt} 
    =
    \left( \Lambda_{P\vectt} \middle| \rho_\mathrm{aux} \right) = \sum_A \left( \Lambda_{P\vectt} \middle| A \right) c_A. 
\end{equation}
The back-transformation \eqref{eq:j:back} yields $\mat{J}^\mathrm{RI}$.
In the \ac{ao} basis, the first and last steps read $b_A = \sum_{\mu\nu} \left( A \middle| \mu\nu \right) D_{\mu\nu}$ and $J_{\mu\nu}^\mathrm{RI} = \sum_A \left( \mu\nu \middle| A \right) c_A$, respectively.

The three-center integrals $\left( A \middle| \Lambda_{P\vectt} \right)$ and the metric $\mat{J}_\mathrm{2c}$ are partitioned by \eqref{eq:split:partition}, with the auxiliary primitives treated like the orbital products.
Each integral matrix has the operator form of \eqref{eq:operator}, with $\mat{S}$ and $\mat{S}^\dagger$ built from the two different sets of functions.
The partition \eqref{eq:split:partition} holds for any choice of the smooth exponents.
In contrast to \eqref{eq:split:exp}, \ac{rihdmej} regards all functions with $\zeta > 0.2 \omega^2$ as sharp,
\begin{equation}\label{eq:ri:split}
    \tilde{\zeta} =
    \begin{cases}
        \omega^2, & \zeta > 0.2 \omega^2, \\
        \zeta, & \text{otherwise},
    \end{cases}
\end{equation}
and uses smaller values of $\omega$ for the three-center integrals and the metric (Supporting Information, Sec.~S5).
Both choices move work from the grids to the short-range part, because two- and three-center short-range integrals are cheaper than the four-center quartets of \ac{hdmej}.

The fitting equations \eqref{eq:ri:fit} are solved with \ac{pcg},\cite{Hestenes1952,Saad2003} which avoids the $\order{N^2}$ storage and $\order{N^3}$ factorization cost.\cite{Lazarski2015,Grajciar2015}
The iterations are preconditioned with a Block-\ac{fsai}.\cite{Kolotilina1993,Janna2010}
The long-range coupling is treated using a coarse space of one $s$-type monopole for each atom,\cite{Nicolaides1987,Tang2009} whose exact solution serves as the initial guess (Supporting Information, Sec.~S5).
After convergence, the coefficients are scaled by a single variational factor (Supporting Information, Sec.~S5).
This makes the energy $E_J^\mathrm{RI} = \tfrac{1}{2} \vectb^\T \vectc$ equal to the functional of Ref.~\citenum{Dunlap2000}, so that its error is quadratic in the residual $\Delta\vectb = \vectb - \mat{J}_\mathrm{2c}\vectc$.
The error of $\mat{J}^\mathrm{RI}$ itself remains linear in the residual, which is therefore converged to $\max_A \abs{\Delta b_A} \le \tau/2$.

\ac{rihdmej} reproduces \ac{rij} with the exact Coulomb metric within $\tau$ and therefore contains the fitting error of the auxiliary basis set.
\Ac{pcg} requires a positive-definite metric, and errors of $\mat{J}_\mathrm{2c}$ enter $\vectc$ amplified by its inverse.
The metric is therefore evaluated with a tolerance well below $\tau$ (Supporting Information, Sec.~S5).
Its condition number also determines the number of iterations, which increases for nearly linearly dependent auxiliary basis sets.

\subsection{Nuclear Gradients}\label{sec:theory:grad}

At a fixed density matrix, the energy $E_J = \tfrac{1}{2} \vectd^\T \mat{A} \vectd$ depends on the position $\vectr_A$ of atom $A$ through the expansion coefficients $E_{P\vectt}^{\mu\nu}$ and the product centers $\vectr_P$.
Moving a center raises the Hermite order by one, as $\partial \Lambda_{P\vectt} / \partial r_{P,c} = \Lambda_{P,\vectt + \vecte_c}$ with $\vecte_c$ being the unit multi-index along the Cartesian axis $c$.
The derivative of the density $\rho$ \wrt\ $\vectr_A$ is therefore again a Hermite expansion, with coefficients $\vectd^{A}_{P\vectt}$ up to order $L_P + 1$.
These coefficients, one for each Cartesian component $c$ of $\vectr_A$, contain the derivative of $d_{P\vectt}$ and the coefficients $d_{P,\vectt - \vecte_c}$ of the next lower order, weighted by $\partial r_{P,c} / \partial r_{A,c}$.
Because $\mat{A}$ is symmetric, the factor $\tfrac{1}{2}$ of $E_J$ cancels,\cite{Pulay1969,Shao2001} and the gradient is given as
\begin{equation}\label{eq:grad}
    \frac{\partial E_J}{\partial \vectr_A}
    =
    \sum_{P} \sum_{\abs{\vectt} \le L_P + 1} \vectd^{A}_{P\vectt}   j_{P\vectt},
\end{equation}
where the Hermite potentials $j_{P\vectt}$ of \eqref{eq:operator} are evaluated up to order $L_P + 1$.
The gradient thus uses the same short-range part and the same grids as the energy, with every product raised by one order.

The grid evaluation is differentiated in the same way.
For a sharp product, the raised order adds one derivative of the B-splines, which is the exact derivative of its grid charges \wrt\ $\vectr_P$, as for the forces in classical \ac{pme}.\cite{Essmann1995,Sagui2004}
For a diffuse product, the Hermite function of the raised order is collocated.
With the grids and the screened quartets held fixed, \eqref{eq:grad} is therefore the exact derivative of the discretized energy.
The grids and the screening also change with the geometry, but this dependence does not have to be differentiated, because it changes the energy only within $\tau$ (Supporting Information, Sec.~S6).
This was verified with a second implementation, which includes this dependence through smooth screening with analytical derivatives of the switching weights and a unified grid; the gradients of both modes agree well below $\tau$.

For \ac{rihdmej}, the variational scaling (S21) makes $E_J^\mathrm{RI}$ equal to the functional in Ref.~\citenum{Dunlap2000}, which is stationary \wrt\ $\vectc$ for the exact fit.
The response of $\vectc$ is therefore not required, and the gradient \wrt\ the position of atom $A$ reads\cite{Pulay1969,Dunlap2000}
\begin{equation}\label{eq:grad:ri}
    \frac{\partial E_J^\mathrm{RI}}{\partial \vectr_A} = \vectc^\T \frac{\partial \vectb}{\partial \vectr_A} - \frac{1}{2} \vectc^\T \frac{\partial \mat{J}_\mathrm{2c}}{\partial \vectr_A} \vectc.
\end{equation}
The orbital-product contribution to $\vectc^\T (\partial\vectb/\partial\vectr_A)$ is evaluated with \eqref{eq:grad}, where $j_{P\vectt}$ is the potential of the auxiliary density.
The derivatives \wrt\ the auxiliary functions are given in Supporting Information, Sec.~S6.

The gradient of the nuclear attraction energy $E_V = \Tr(\mat{D}\mat{V})$ uses \eqref{eq:grad} with the potentials $v_{P\vectt}$ of \eqref{eq:nuc:operator} in place of $j_{P\vectt}$.
In addition, it contains the derivative \wrt\ the positions of the charges, which is given by $-Z_I$ times the electric field of the electron density at each charge $I$.

\section{Implementation}\label{sec:implement}

The three methods \ac{hdmej}, \ac{rihdmej}, and \ac{hdmev} are implemented in the open-source C library \texttt{libhdme}.
The code is publicly available at \url{https://github.com/lukaswittmann/libhdme} under the MPL-2.0 license.
The library is parallelized with OpenMP, uses a standard FFTW3-interface \ac{fft}\cite{Frigo2005} and BLAS/LAPACK libraries, and provides a C interface and a Python interface to PySCF.\cite{Sun2018,Sun2020}
The density-independent setup and $\mat{V}$ are computed once per geometry, whereas $\mat{J}$ is built in every \ac{scf} iteration, optionally from the difference density (Supporting Information, Sec.~S8).
The short-range part is evaluated with McMurchie--Davidson kernels (Supporting Information, Sec.~S2).

\section{Computational Details}\label{sec:comp_details}

All \ac{hdmej}, \ac{rihdmej}, and \ac{hdmev} calculations were performed with a development version of \texttt{libhdme} 1.0.0 with default settings and a tolerance of $\tau = 10^{-8}$, if not specified otherwise.
The construction of these default parameters and the resulting residual error are detailed in Supporting Information, Sec.~S7.

All reference integrals and the conventional $\matJ$ and \ac{rij} Coulomb matrices were computed with PySCF 2.15.1.\cite{Sun2018,Sun2020}
For comparison, RI-J, MARI-J,\cite{Sierka2003} and LMI-DF\cite{Grajciar2015} (in RIPER) were used in TURBOMOLE 8.0.1,\cite{TURBOMOLE8,Franzke2023,Balasubramani2020,Ahlrichs1989} and Split-RI-J\cite{Neese2003} and RI-BUPO/J\cite{Neese2025} in ORCA 6.1.1.\cite{Neese2025ORCA}
All-electron GAPW\cite{Lippert1999,Krack2000} with a free-space Poisson solver\cite{Martyna1999,Genovese2006} was used in CP2K 2026.2,\cite{Kuhne2020} and conventional $\matJ$, RI-J, and CFMM\cite{White1994,White1996} builds in Q-Chem 7.0.0.\cite{epifanovsky_Software_2021}
The settings of all programs are listed in Supporting Information, Sec.~S9.

The PBE functional\cite{Perdew1996} with the D4 dispersion correction\cite{d4} was used together with the def2-SVP, def2-TZVP, and def2-QZVP orbital basis sets\cite{Weigend2005} and the def2/J auxiliary basis set\cite{Weigend2006} for all density-fitting methods.
In the following, only deviations from these programs, methods, and settings are stated.

The accuracy tests (\secref{sec:results:accuracy}) additionally used the diffuse def2-SVPD and def2-TZVPD basis sets.\cite{Rappoport2010}
The reference for \ac{hdmej} and \ac{rihdmej} was the conventional $\matJ$ and the exact \ac{rij} Coulomb matrix, respectively, in the same basis and auxiliary basis set.

Interaction energies were computed for the S66$\times$8\cite{brauerS66x8BenchmarkNoncovalent2016} and L7\cite{sedlak2013} benchmark sets with \ac{hf} and PBE and the def2-TZVP and def2-TZVPD basis sets.
All \ac{hf} calculations used exact four-center exchange.
Here, the conventional $\matJ$ and \ac{rij} were computed with PySCF, ORCA, and TURBOMOLE, in addition to RI-BUPO/J and \ac{marij}.

The geometry optimizations (\secref{sec:results:grad}) were performed with the def2-SVP basis set and geomeTRIC 1.1.1\cite{Wang2016} in PySCF.
The default convergence criteria of geomeTRIC were used:
energy change below $\SI{e-6}{\hartree}$, largest gradient component below $\SI{4.5e-4}{\hartree\per\bohr}$ (\ac{rms} $\num{3.0e-4}$), and largest displacement below $\SI{1.8e-3}{\angstrom}$ (\ac{rms} $\num{1.2e-3}$).
The \ac{scf} energy was converged to $\SI{e-8}{\hartree}$ with the PySCF integration grid of level 3 for the \ac{xc} part.
The \ac{hdmej} and \ac{rihdmej} optimizations used incremental Coulomb builds (Supporting Information, Sec.~S8) and \ac{hdmev} for the nuclear attraction; the reference optimizations used the PySCF integrals and gradients with otherwise identical settings.

The analytical gradients were compared to numerical gradients from four-point central differences with a step of $\SI{2e-3}{\bohr}$.
For this comparison, \ac{hf} with the def2-SVP basis set was used to remove possible noise arising from the \ac{xc} integration grid.
The exchange matrix was computed with RI-K in PySCF with the def2/JK auxiliary basis set.\cite{Weigend2008}
The \ac{scf} was converged to $\SI{e-12}{\hartree}$ in the energy and to $\num{e-8}$ in the orbital gradient with full (non-incremental) Coulomb builds.

Outside full \ac{scf} runs, the element errors were evaluated with the atomic-superposition initial guess, and the single-build timings of \texttt{libhdme} and PySCF with a banded density matrix (Supporting Information, Sec.~S8).
For \texttt{libhdme}, the fastest of three full Coulomb builds was reported.
For TURBOMOLE, ORCA, and CP2K, the fastest per-build times were taken from the \ac{scf} timing breakdowns over three builds.

Unless noted otherwise, all computations were run on 16 cores of an (otherwise empty) AMD EPYC 7763 CPU.
The geometry optimizations were run on 8 to 48 cores of Intel Xeon Platinum 8468 nodes, with the same number of cores for each method and the reference.
The scaling with the system size and the number of cores (\secref{sec:results:scaling}) was measured on a node with four Intel Xeon Gold 6416H CPUs (18 cores and \SI{1}{TB} of memory per socket).

The structures of all solvent droplets were optimized with SURFF.\cite{desouza_SURFF_2026}
Molecules were visualized using xyzrender\cite{goodfellow_GraphBased_2026} and ChimeraX.\cite{Pettersen2020}

\section{Results and Discussion}

In the following, all methods use integral-direct \ac{scf} procedures and all \ac{hdme} approaches use $\tau = 10^{-8}$ by default, if not noted otherwise.
Before the individual tests, two applications illustrate what the methods provide in practice; the following sections go into more detail and numerically validate these.

\begin{figure}[h]
    \centering
    \includegraphics[scale=1]{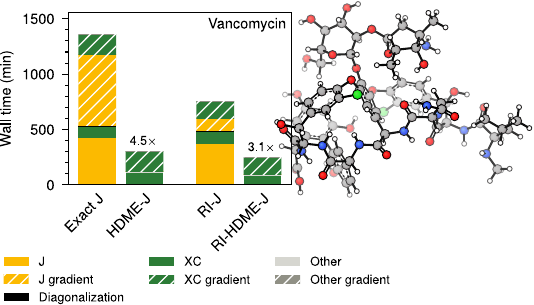}
    \caption{
        Wall time of the geometry optimization of vancomycin (176 atoms, PBE-D4/def2-SVP, $\tau = 10^{-8}$, PySCF, 48 cores) with the conventional $\matJ$, HDME-J, RI-J, and RI-HDME-J, separated into its contributions.
        The optimization takes 69 steps with the conventional $\matJ$ and HDME-J and 70 steps with RI-J and RI-HDME-J.
    }
    \label{fig:res:showcase:opt}
\end{figure}
The first example is the geometry optimization of vancomycin (176 atoms) at the PBE-D4/def2-SVP level of theory on 48 cores (\figref{fig:res:showcase:opt}).
With \ac{hdmej}, it takes $\SI{5.0}{h}$ instead of $\SI{22.6}{h}$ with the conventional $\matJ$ ($4.5\times$ faster), and with \ac{rihdmej} $\SI{4.1}{h}$ instead of $\SI{12.6}{h}$ with \ac{rij} ($3.1\times$ faster).
The number of steps is the same, and the final energies agree within $\SI{2.0e-10}{\hartree}$ and $\SI{1.1e-8}{\hartree}$ (\secref{sec:results:grad}).
The Coulomb part reduces from \SI{78}{\percent} and \SI{64}{\percent} of the total wall time to \SI{3}{\percent} and \SI{2}{\percent}, respectively, making the \ac{xc} part the computational bottleneck with more than \SI{90}{\percent} of the total wall time.

\begin{figure}[h]
    \centering
    \includegraphics[scale=1]{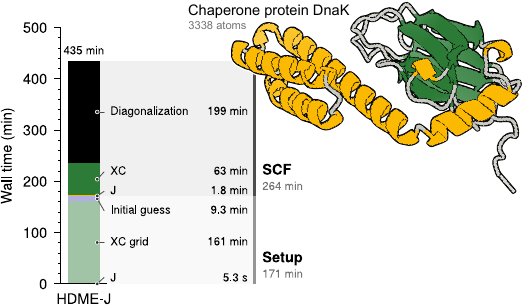}
    \caption{
        Wall time of the setup and 15 SCF cycles of the chaperone protein DnaK\cite{Zahn2013} (3338 atoms, \num{31622} basis functions, PBE/def2-SVP, PySCF integration grid level 1, $\tau = 10^{-8}$) with HDME-J, separated into its contributions.
        Computed on 72 cores of Intel Xeon Gold 6416H CPUs.
    }
    \label{fig:res:showcase:energy}
\end{figure}
The second example is the single-point energy of the chaperone protein DnaK\cite{Zahn2013} (3338 atoms, \num{31622} basis functions) at the PBE/def2-SVP level of theory (\figref{fig:res:showcase:energy}).
It is computed with \ac{hdmej}, \ie, with the conventional $\matJ$ (within $\tau = 10^{-8}$) and without density fitting.
The 16 builds of this matrix in the 15 \ac{scf} cycles take $\SI{1.8}{min}$, \ie, less than \SI{1}{\percent} of the $\SI{264}{min}$ total wall time.
The diagonalization, which scales as $\order{N^3}$, takes around \SI{75}{\percent} and is the time-limiting step for systems of this size.
With the conventional $\matJ$ and \ac{rij}, the Coulomb builds would take around $\SI{43}{h}$ and $\SI{7}{h}$, as estimated by extrapolating the build times of the water clusters.

Overall, the Coulomb part is no longer a relevant cost in either case: the \ac{xc} part (energy and gradient) limits the optimization and the diagonalization the large \ac{scf}.

\subsection{Accuracy}\label{sec:results:accuracy}

As a first test, I show how the tolerance $\tau$ of \ac{hdme} controls the element errors.
For this, $\mat{J}$ and $\mat{V}$ were computed for 180 structures with 2 to \num{15136} atoms at $\tau = 10^{-6}$, $10^{-8}$, and $10^{-10}$ and compared element by element with the exact $\mat{J}$ and $\mat{V}$.
The set contains the molecules of the optimization set (\secref{sec:results:grad}), small biomolecules, solvent droplets, glycine and peptide chains, proteins, and nucleic acids.
These were computed in the def2-SVP (158 structures), def2-TZVP (55), and def2-QZVP (26) basis sets, with up to \num{146000} basis functions.
The 54 molecules of the optimization set, which include anions, were additionally computed in the diffuse def2-SVPD and def2-TZVPD basis sets.
This gives 347 combinations of structure and basis set for each method and tolerance (324 valid reference cases for \ac{rihdmej} at $\tau = 10^{-10}$, Tab.~S2).
All elements were compared for systems with up to around \num{10000} basis functions.
For the larger systems, a random sample of \SI{1}{\percent} (up to around \num{34000} basis functions) or \SI{0.1}{\percent} of the elements was compared.

\begin{figure}[h!]
    \centering
    \includegraphics[scale=1]{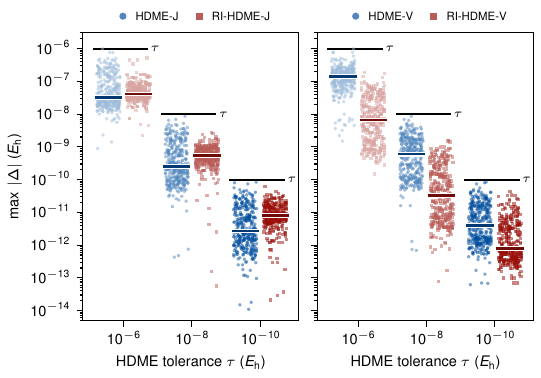}
    \caption{
        Largest element error of $\mat{J}$ (left) and $\mat{V}$ (right) \wrt\ the exact results as a function of the tolerance $\tau$ for 180 structures with 2 to \num{15136} atoms in five basis sets.
        Each point is one combination of structure and basis set, the colored lines are the medians, and the black bars mark $\tau$.
        RI-HDME-V denotes $\mat{V}$ built with the split and the grids of RI-HDME-J.
    }
    \label{fig:res:accuracy}
\end{figure}

The results are shown in \figref{fig:res:accuracy} and listed for each system in Tab.~S2.
For all systems and tolerances, the largest element error stays below $\tau$.
The largest errors of \ac{hdmej} and \ac{hdmev} are $0.99\tau$, $0.86\tau$, and $0.84\tau$ for $\tau = 10^{-6}$, $10^{-8}$, and $10^{-10}$, respectively (\num{9.9e-7}, \num{8.6e-9}, and \SI{8.4e-11}{\hartree}).
The largest errors of the RI variant \ac{rihdmej} are $0.52\tau$, $0.27\tau$, and $0.62\tau$ (\num{5.2e-7}, \num{2.7e-9}, and \SI{6.2e-11}{\hartree}).
The median errors are much lower, with around $0.03\tau$ for \ac{hdmej} (\num{3.2e-8}, \num{2.5e-10}, and \SI{2.7e-12}{\hartree}) and $0.04\tau$ to $0.08\tau$ for \ac{rihdmej}.
The errors follow the given tolerance over four orders of magnitude; a tighter $\tau$ converges \ac{hdmej} to the conventional $\matJ$ and \ac{rihdmej} to the exact \ac{rij} matrix.
Diffuse basis functions do not change the result; the largest errors for def2-SVPD and def2-TZVPD are similar to the ones observed with def2-SVP and def2-TZVP.

The errors of \ac{hdmej} and \ac{hdmev} grow slightly with the system size, \eg, from $0.17\tau$ to $0.86\tau$ for chloroform droplets with \num{1000} to \num{10000} atoms (at $\tau = 10^{-8}$).
For systems with more than \num{2000} atoms, the largest error occurs in 298 of 321 cases in an element whose shell pair is removed by the screening (Supporting Information, Sec.~S1).
The error of such an element is the neglected interaction of its small product density with the potential of all electrons ($\mat{J}$) or of all nuclei ($\mat{V}$).
The screening is based on the shell pair alone (Eq.~S3) and not on the potential it interacts with.
The largest errors of $\mat{J}$ and $\mat{V}$ accordingly occur in the same element; as these have opposite signs, they cancel in $\mat{J} + \mat{V}$, which enters the Kohn--Sham matrix.

The errors of \ac{rihdmev} are generally lower than those of \ac{hdmev}, with largest errors of $0.19\tau$, $0.16\tau$, and $0.43\tau$.
The largest errors are found for elements of two basis functions centered at the same atom (658 of \num{1021} cases).

The resulting Coulomb energy errors per atom were evaluated at $\tau = 10^{-8}$ on the structures of \secref{sec:results:comparison}.
Against the conventional $\matJ$ (72 cases across 39 structures with 9 to 451 atoms), \ac{hdmej} yields a maximum error of \SI{1.2e-10}{\hartree}.
All 72 errors are negative, reflecting the small extensive truncation residual (Supporting Information, Sec.~S7).
Against exact \ac{rij}, \ac{rihdmej} yields a maximum error of \SI{1.9e-9}{\hartree}.
Both are far below the $\tau = 10^{-8}$ tolerance.
For comparison, the \ac{rij} density-fitting error itself has a maximum of \SI{2.0e-4}{\hartree} against the conventional $\matJ$, five orders of magnitude larger.

\begin{figure}[h!]
    \centering
    \includegraphics[scale=1]{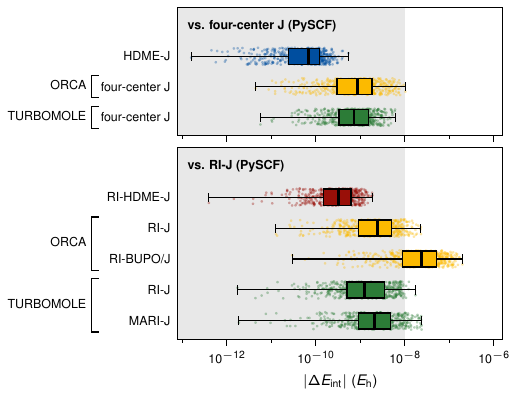}
    \caption{
        Absolute deviations of the HF/def2-TZVP interaction energies of the S66$\times$8 set\cite{brauerS66x8BenchmarkNoncovalent2016} from PySCF with the conventional $\matJ$ (top) and with RI-J (bottom).
        HDME-J and RI-HDME-J use $\tau = 10^{-8}$, and all methods use exact four-center exchange.
        Each point is one dimer; the boxes show the median and the quartiles, and the whiskers the full range.
        The gray area marks deviations below \SI{e-8}{\hartree}.
    }
    \label{fig:res:interaction}
\end{figure}

To test how these errors affect relative energies of self-consistent calculations, interaction energies of the 528 dimers of the S66$\times$8 set\cite{brauerS66x8BenchmarkNoncovalent2016} (\figref{fig:res:interaction}) are computed using \ac{hf}.
\ac{hdmej} deviates from the conventional $\matJ$ of PySCF by at most \SI{5.4e-10}{\hartree}.
Similarly, \ac{rihdmej} deviates from \ac{rij} in PySCF by at most \SI{1.9e-9}{\hartree}.
Both maxima are below the median deviations of the other methods, which are \SI{2.5e-9}{\hartree} for \ac{rij} in ORCA, \SI{4.5e-9}{\hartree} for \ac{rij} in TURBOMOLE, \SI{6.2e-9}{\hartree} for \ac{marij}, and \SI{4.3e-8}{\hartree} for RI-BUPO/J.
These results should not be interpreted as a ranking of the programs.
The \ac{hdme} calculations share the \ac{scf} procedure and the exchange integrals with the PySCF reference, whereas the deviations of ORCA and TURBOMOLE also contain their own integral screening and \ac{scf} convergence thresholds.
With the default settings of the programs, the \ac{scf} energy is converged only to \SIrange{e-8}{e-6}{\hartree}.
The agreement between independent programs within around \SI{e-8}{\hartree} for the conventional $\matJ$ is thus at the level of the \ac{scf} convergence itself.
The values do show, however, that the error of the \ac{hdme} approach is smaller than the set tolerance of \SI{e-8}{\hartree} and smaller than the differences between established programs for the same method.
The results are the same for the larger complexes of the L7 set\cite{sedlak2013} (48 to 112 atoms), the diffuse def2-TZVPD basis set, and PBE (Supporting Information, Sec.~S10).
In all cases, \ac{hdmej} and \ac{rihdmej} stay within \SI{e-8}{\hartree} of their respective reference.

Overall, the tolerance bounds the element errors of $\mat{J}$ and $\mat{V}$ for all tested structures and basis sets.
The errors of the separate \ac{hdmej} and \ac{hdmev} matrices approach $\tau$ for the largest systems because of neglected shell pairs.
Within this tolerance, \ac{hdmej} reproduces the conventional $\matJ$ and \ac{rihdmej} the exact \ac{rij} matrix.
The resulting errors for computed interaction energies are below the set tolerance of \SI{e-8}{\hartree}.

\subsection{Scaling}\label{sec:results:scaling}

The next step is showing the computational scaling of the methods, especially \wrt\ system size, but also number of cores and the tolerance.
To test the computational scaling with system size, the setup and build times were measured for water clusters of \num{1000} to \num{168000} molecules in def2-SVP (\num{3000} to \num{504000} atoms, \num{24000} to \num{4032000} basis functions).
These runs used all 72 cores of the four-socket node (\secref{sec:comp_details}).

\begin{figure}[h!]
    \centering
    \includegraphics[scale=1]{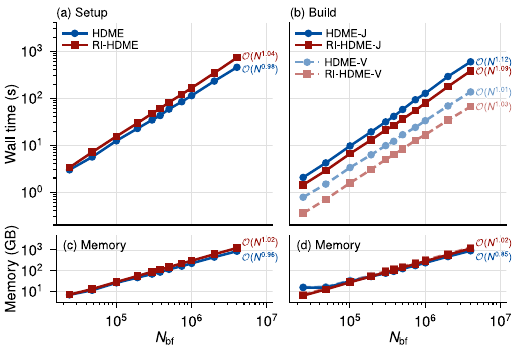}
    \caption{
        Wall time (top) and peak memory (bottom) of the setup (a, c) and of one build (b, d) for water clusters with \num{1000} to \num{168000} molecules (def2-SVP, \num{24000} to \num{4032000} basis functions, $\tau = 10^{-8}$) on 72 cores.
        The peak memory during a build is shown without the density and without $\mat{J}$ or $\mat{V}$.
        For the two largest clusters, a single build was timed.
    }
    \label{fig:res:scaling}
\end{figure}

The wall times and the peak memory usage for the setup and build steps are shown in \figref{fig:res:scaling}.
The setup of \ac{hdme} and \ac{rihdme} and the builds of $\mat{J}$ and $\mat{V}$ scale linearly with the system size.
On up to 18 cores of one socket, the builds of \ac{hdmej} and \ac{hdmev} grow as $N_\mathrm{bf}^{1.03}$ and $N_\mathrm{bf}^{1.01}$ to $N_\mathrm{bf}^{1.02}$, respectively (see Fig.~S10).
The larger exponent of \ac{hdmej} on the 72-core runs of \figref{fig:res:scaling} arises from the use of four sockets, on which its parallel efficiency decreases with the system size (see below).
The \ac{rihdmej} build grows as $N_\mathrm{bf}^{1.07}$ to $N_\mathrm{bf}^{1.09}$ for all numbers of cores, because the number of \ac{pcg} iterations increases with cluster size.
For the largest cluster with \num{504000} atoms, a Coulomb build takes only \SI{595}{\second} with \ac{hdmej} and \SI{380}{\second} with \ac{rihdmej}; the latter uses over \num{11.9} million auxiliary functions.
The nuclear attraction matrix construction takes \SI{136}{\second} and \SI{66}{\second}, and the setup \SI{454}{\second} (including \ac{fft} planning) and \SI{729}{\second}, respectively.
The required memory also grows linearly and reaches \SI{0.90}{TB} (\ac{hdmej}) and \SI{1.16}{TB} (\ac{rihdmej}) during a build of the largest cluster, \ie, around \SI{0.2}{MB} and \SI{0.3}{MB} per basis function.
Around \SI{95}{\percent} of this memory is data of the grids and of the primitive products that is computed once in the setup and reused in every build.
For comparison, a single dense matrix of this size would require \SI{130}{TB}.

The scaling with the number of cores was measured for the clusters with up to \num{1008000} basis functions (Fig.~S9).
The processor lowers its clock from \SI{4.2}{GHz} with one busy core to \SI{2.7}{GHz} with 18 busy cores, so that all wall times are scaled to a constant clock in the following.
On the 18 cores of one socket, the builds of \ac{hdmej} and $\mat{V}$ are then faster than on a single core by a factor of 17 to 18, \ie, the parallel efficiency is at least \SI{93}{\percent}.
For \ac{rihdmej}, the factor is 19 to 20, which indicates that the clock ratio, measured for \ac{hdmej}, is not exactly transferable between the methods.
With all 72 cores on four sockets, the speedups are 42 to 54 (\ac{hdmej}), 54 to 58 (\ac{rihdmej}), and 60 to 63 ($\mat{V}$), which corresponds to efficiencies of \SIrange{58}{87}{\percent}.
The reason for this inefficiency is the memory access across the sockets (NUMA domains) of the quad-CPU machine in the short-range part.

Finally, the dependence of the cost on the tolerance was measured for glycine chains with 101 to \num{10006} atoms (def2-SVP, 16 cores, Fig.~S8).
Going from the default $\tau = 10^{-8}$ to $10^{-6}$ saves \SIrange{33}{39}{\percent} of the build time with \ac{hdmej} and \SIrange{32}{41}{\percent} with \ac{rihdmej}.
Going to $10^{-10}$ instead costs \SIrange{45}{49}{\percent} and \SIrange{42}{56}{\percent} more.
The scaling with the system size is unchanged.
This weak dependence arises because $\tau$ enters the reciprocal-space cutoff of (S14) and the range of the short-range kernel only through $\ln(1/\tau)$.

Overall, the wall time and the memory of all builds grow nearly linearly with the system size up to four million basis functions.
The builds reach a parallel efficiency of at least \SI{93}{\percent} on one socket at constant clock, and six additional digits of accuracy cost a factor of around three.

\subsection{Comparison to Established Methods}\label{sec:results:comparison}

\begin{figure*}
    \centering
    \includegraphics[scale=1]{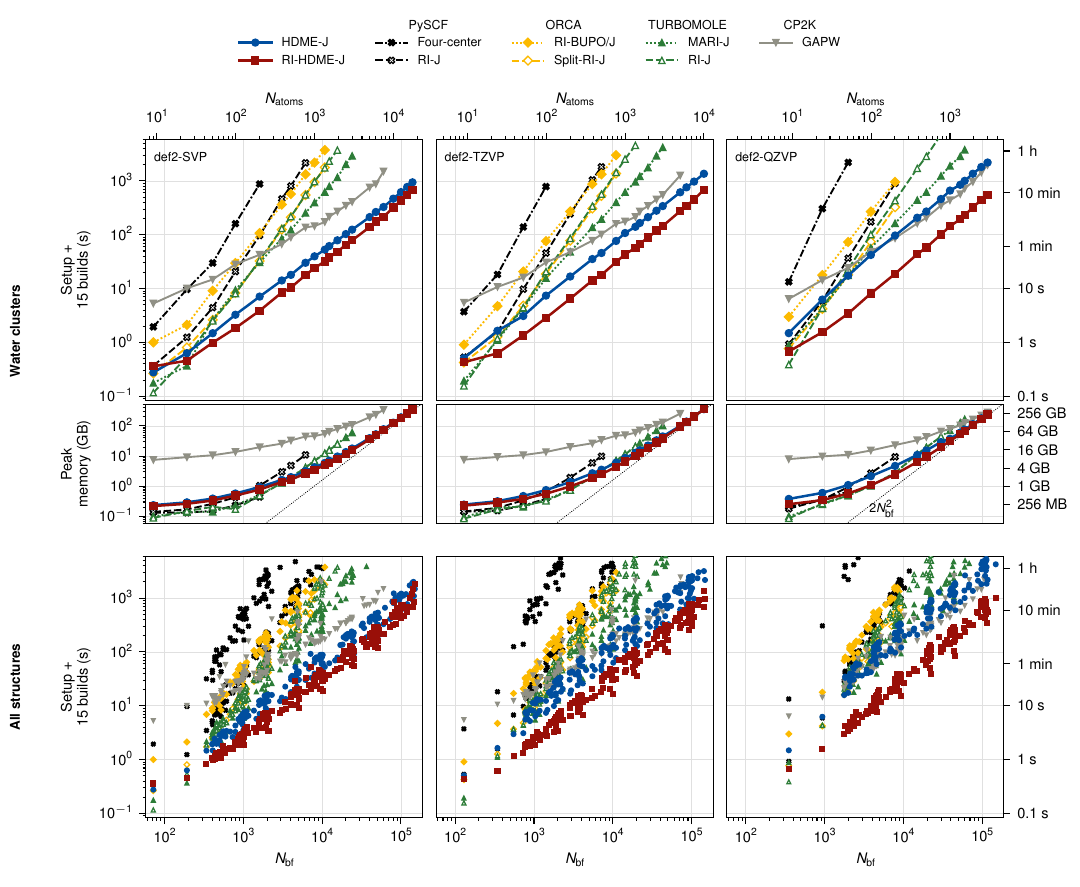}
    \caption{
        Wall time of the Coulomb part of a simulated SCF (setup and 15 Coulomb builds) on 16 cores with the def2-SVP, def2-TZVP, and def2-QZVP basis sets (columns).
        The first row shows water clusters with up to \num{17499} atoms, the second row the peak memory of these runs, and the third row all structures of the test set.
        The dashed line is the memory of the dense density and Coulomb matrices.
        The steeper increase of the GAPW timings for the largest water clusters results from memory being distributed over both CPUs of the node, \ie, over several NUMA domains.
    }
    \label{fig:res:comparison}
\end{figure*}

To compare to other established methods, I use the wall time of the Coulomb part for a simulated \ac{scf} (setup and 15 builds) with the default settings of every program (Supporting Information, Sec.~S9).
This means that thresholds are not matched to equal accuracy and the density used differs between programs.
The test set contains 201 structures computed with up to three basis sets and up to \num{150000} basis functions.
It includes systematically increasing water clusters (9 to \num{17499} atoms), 76 other solvent clusters, 77 polypeptide chains, and 27 biomolecules.
The results are shown in \figref{fig:res:comparison} and listed in Tab.~S1.
Additional timings for Q-Chem (conventional $\matJ$, RI-J, and CFMM) and TURBOMOLE RIPER (LMI-DF) are provided in Fig.~S11 and Tab.~S1 to improve clarity in \figref{fig:res:comparison}.
While the conventional $\matJ$ and \ac{rij} implementations in Q-Chem exhibit comparable performance to the other codes, CFMM and LMI-DF yield longer runtimes.
The first two rows show the computational cost and memory usage for the systematically increasing water clusters;
the third row shows results for all structures of the test set.
\ac{hdmej} and \ac{rihdmej} finished all 511 cases; all other approaches either hit the time ($\SI{300}{s}$ per $\matJ$ build) or memory limit ($\SI{220}{GB}$).

Besides the conventional builds of PySCF and Q-Chem (within their integral screening), only \ac{hdmej} yields the conventional $\matJ$ (within $\tau$, \secref{sec:results:accuracy}).
All other computed methods use some form of approximation (\eg, auxiliary basis, or GAPW, see below).
Further approaches also converge to the conventional $\matJ$ without an auxiliary basis set, \eg, \ac{cfmm},\cite{White1994,White1996} the \ac{ftc} method,\cite{FustiMolnar2002b,FustiMolnar2005} and \ac{qem};\cite{Chang2012} of these, only \ac{cfmm} is included here (single-core timings).
In all 118 cases where the conventional $\matJ$ build of PySCF could be completed (up to \num{4600} basis functions), \ac{hdmej} offers the exact Coulomb matrix with a speedup of $7$ to $330\times$.
\ac{hdmej} computes the largest water cluster with \num{17499} atoms (\num{139992} basis functions) in \SI{943}{s}, \ie, \SI{61}{s} per build.
The exact \ac{hdmej} is also faster than all tested density-fitting or multipole methods for all systems with more than 24 atoms at def2-SVP and more than 60 atoms at def2-TZVP and def2-QZVP.
At around \num{10000} basis functions with def2-SVP (\num{1350} atoms), \ac{hdmej} is $33\times$ faster than RI-J (TURBOMOLE) or Split-RI-J (ORCA), $71\times$ faster than RI-BUPO/J, and around $12\times$ faster than MARI-J.
The speedup grows with the number of atoms and hardly depends on the basis set.
With def2-QZVP, for example, \ac{hdmej} is $4.5\times$ faster than RI-J at 201 atoms and $16\times$ faster at 768 atoms.
Against MARI-J, the speedup is smaller for larger basis sets, with $1.7\times$ at 201 atoms and $3.8\times$ at \num{1536} atoms with def2-QZVP.
Only two approximate methods surpass \ac{hdmej} for some structures of the set with the larger basis sets.
MARI-J is faster for linear structures (\eg, glycine chains, at most $1.7\times$) up to 703 atoms.
GAPW is faster for 20 of 124 structures with def2-TZVP and 87 of 112 with def2-QZVP (median $1.6\times$, at most $3.3\times$).
GAPW is, however, approximate through its local expansion of the density, which is fixed by the orbital basis,\cite{Kuhne2020} and requires around three to five times more memory than \ac{hdmej} for these cases.
In these cases, \ac{rihdmej} is faster than GAPW and MARI-J.

\ac{rihdmej} is faster than all tested methods of other programs for all cases above $24$ atoms.
Its speedup over \ac{hdmej} increases with the size of the basis set, with medians of $2\times$ (def2-SVP), $4\times$ (def2-TZVP), and $6\times$ (def2-QZVP) and up to $9\times$ with def2-QZVP.

At around \num{10000} basis functions, \ac{rihdmej} is one to two orders of magnitude faster than density-fitting and multipole methods, and two to three orders of magnitude faster at around \num{100000} basis functions (power-law extrapolation).
For the largest cluster around \num{10000} basis functions across all three basis sets, \ac{rihdmej} is $51$--$117\times$ faster than RI-BUPO/J, $17$--$56\times$ than Split-RI-J and RI-J, $9$--$19\times$ than MARI-J, and around $5\times$ than GAPW.
The cost of \ac{rihdmej} is nearly independent of the basis set at equal $N_\mathrm{bf}$ as the auxiliary functions replace the shell-pair products.
The largest water cluster for each basis set (\num{117000} to \num{143000} basis functions) takes \SIrange{556}{683}{s} for the simulated \ac{scf}, \ie, \SIrange{36}{43}{s} per build.

The scaling with the system size was obtained from fits of $a N_\mathrm{bf}^p$ to the simulated \ac{scf} times of the water clusters with at least 200 atoms, for each method up to its largest completed cluster.
The density-fitting methods scale quadratically ($p = 2.1$ for RI-J in TURBOMOLE and for Split-RI-J), since every significant shell pair interacts with all auxiliary functions.
The multipole-based methods lower the exponent to $1.8$--$1.9$ (RI-BUPO/J) and $1.5$--$1.7$ (MARI-J) but do not reach linear scaling for the tested system sizes.
As \ac{hdmej} and \ac{rihdmej} both scale linearly, the speedups over the density-fitting and multipole-based methods therefore grow with the system size.
GAPW is the only other method with an exponent close to one ($0.9$--$1.1$).
The speedup of \ac{rihdmej} over GAPW therefore changes little with the system size (around $5\times$ at \num{10000} basis functions, $3.6$--$7.0\times$ for the largest common clusters).

The peak memory of the water cluster computations is shown in the second row of \figref{fig:res:comparison}.
For large systems, the memory of the \ac{hdmej} and \ac{rihdmej} runs is dominated by the density and Coulomb matrices (dashed line), \eg, \SI{352}{GB} at \num{139992} basis functions, of which \SI{314}{GB} are the two matrices.
The builds themselves require memory that grows linearly with the system size (\secref{sec:results:scaling}).
For all cases with more than \num{5000} basis functions, TURBOMOLE requires a similar amount of memory as \ac{hdmej}, whereas GAPW requires around 5 times more.
The peak memory of ORCA is not reported, because it could not be measured reliably due to the \acs{mpi} parallelization.
GAPW already requires \SI{7.5}{GB} for the smallest water cluster with 9 atoms and \SI{345}{GB} at \num{60000} basis functions (\ac{hdmej}: \SI{78}{GB}), and 68 of its 447 runs ran out of memory.

The setup time of all programs is compared in Fig.~S11.
For \ac{hdmej}, the setup takes $0.15$ builds (median), \ie, \SI{1}{\percent} of the simulated \ac{scf}.
For \ac{rihdmej}, it takes $0.75$ builds (\SI{5}{\percent}), because the metric of the auxiliary basis and its preconditioner are computed in this step.
The setups of RI-J and MARI-J in TURBOMOLE are also small (\SI{0.9}{\percent} and \SI{2.1}{\percent}) but grow as $N_\mathrm{bf}^{2.3}$, whereas those of ORCA amount to $1.7$ to $2.2$ builds ($10$ to \SI{13}{\percent}).
Because the setups are small compared with the builds, the speedups depend only weakly on the number of builds assumed for the simulated \ac{scf}.
Computed from a single build instead, they change by less than \SI{15}{\percent} in \SI{95}{\percent} of all comparisons, so that the choice of 15 builds does not affect the conclusions.

Overall, \ac{hdmej} is the fastest method that yields the conventional $\matJ$.
As it scales linearly and the conventional $\matJ$ build does not, its speedup grows with the system size, \eg, from $7\times$ at 9 atoms to $124\times$ at 201 atoms for the water clusters with def2-SVP (PySCF).
It is surpassed only by approximate methods for parts of the set with the larger basis sets.
\ac{rihdmej} is the fastest of all tested methods for all systems with more than 24 atoms with all three basis sets, at a memory demand similar to that of TURBOMOLE and below that of GAPW.

Because the nuclear gradients reuse the same split and grids, they achieve similar speedups only at raised order (\secref{sec:theory:grad}), reaching $290\times$ (\ac{hdmej}) and $92\times$ (\ac{rihdmej}) compared to their respective reference approaches (\secref{sec:results:grad}).

\subsection{Nuclear Gradients \& Geometry Optimizations}\label{sec:results:grad}

\begin{table*}[ht!]
    \centering
        \begin{minipage}[c]{0.75\textwidth}
        \caption{
            Geometry optimizations with HDME-J and RI-HDME-J compared to those with the conventional $\matJ$ and \acs{rij} (PBE-D4/def2-SVP, $\tau = 10^{-8}$): largest differences of the final energy and structure (RMSD), and speedup of the whole optimization (wall time).
            For the small (54 structures) and medium-sized (12) sets, the largest differences and the median speedup are given.
            The number of optimization steps is identical within each pair for all 70 structures.
        }
        \label{tab:res:opts}
            \setlength{\tabcolsep}{3pt}
            \small
            \begin{tabular}{lrrrrrrr}
                \toprule
                 & & \multicolumn{3}{c}{HDME-J vs conventional J} & \multicolumn{3}{c}{RI-HDME-J vs RI-J} \\
                \cmidrule(lr){3-5}\cmidrule(lr){6-8}
                \multirow{2}{*}{System} & \multirow{2}{*}{Atoms}
                       & \multicolumn{1}{c}{$\max|\Delta E|$}
                       & \multicolumn{1}{c}{$\max$ RMSD}
                       & \multirow{2}{*}{Speedup}
                       & \multicolumn{1}{c}{$\max|\Delta E|$}
                       & \multicolumn{1}{c}{$\max$ RMSD}
                       & \multirow{2}{*}{Speedup} \\
                       &
                       & \multicolumn{1}{c}{(\si{\hartree})}
                       & \multicolumn{1}{c}{(\si{\angstrom})}
                       &
                       & \multicolumn{1}{c}{(\si{\hartree})}
                       & \multicolumn{1}{c}{(\si{\angstrom})}
                       & \\
                \midrule
                Small & 2--43 & \num{2.3e-8} & \num{8.8e-5} & 2.9 & \num{3.4e-9} & \num{4.3e-5} & 1.0 \\
                Medium & 53--98 & \num{2.2e-8} & \num{5.3e-5} & 3.2 & \num{7.3e-8} & \num{3.3e-4} & 1.3 \\
                \midrule
                Paclitaxel & 113 & \num{4.8e-8} & \num{4.3e-5} & 4.3 & \num{1.2e-9} & \num{1.8e-6} & 2.0 \\
                Chlorophyll $a$ & 137 & \num{1.3e-9} & \num{3.4e-7} & 5.0 & \num{2.0e-10} & \num{2.4e-6} & 2.1 \\
                Valinomycin & 168 & \num{5.3e-9} & \num{3.5e-6} & 4.8 & \num{2.2e-7} & \num{1.4e-4} & 1.9 \\
                Vancomycin & 176 & \num{2.0e-10} & \num{7.8e-7} & 4.5 & \num{1.1e-8} & \num{3.8e-6} & 3.1 \\
                \bottomrule
            \end{tabular}
    \end{minipage}
    \hfill
    \begin{minipage}[c]{0.24\textwidth}
        \centering
        \includegraphics[scale=1]{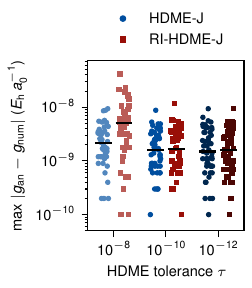}
        \captionof{figure}{
            Largest difference between the analytical and numerical gradient (HF/def2-SVP) of 49 structures.
            Each point is one structure; the bars are the medians.
        }
        \label{fig:res:grad}
    \end{minipage}
\end{table*}

In this section, I compare the agreement of the analytical and numerical gradients of \ac{hdmej} and \ac{rihdmej}.
Afterwards, final geometries and energies after optimization obtained with \ac{hdmej} and \ac{rihdmej} are compared to their references (conventional $\matJ$ and \ac{rij}).
Each of the four optimizations uses the def2-SVP basis set and identical settings (same optimizer, \ac{xc} grid, and number of cores, \secref{sec:comp_details}).
The test set contains 70 structures, 54 small (2 to 43 atoms), 12 medium-sized (53 to 98 atoms), and four biomolecules (113 to 176 atoms).

Analytical and numerical \ac{hf} gradients (\secref{sec:comp_details}) are compared for 49 of the 54 small structures (\figref{fig:res:grad}).
For four metal complexes, the \ac{scf} of the initial or of a displaced structure did not converge within 200 cycles, which was also the case with the conventional $\matJ$ and \ac{rij}.
The helium dimer at $\SI{0.1}{\angstrom}$ was left out, because the finite-difference error of its gradient of $\SI{106}{\hartree\per\bohr}$ is large.
Overall, the largest deviation for \ac{hdmej} is $\SI{9.4e-9}{\hartree\per\bohr}$ and does not change noticeably with a tighter tolerance; the remaining deviation is the error of the finite-difference derivative.
For \ac{rihdmej}, the largest deviation at $\tau = 10^{-8}$ is $\SI{4.2e-8}{\hartree\per\bohr}$; it decreases to $\num{1.2e-8}$ at $\tau = 10^{-10}$ and to $\SI{9.5e-9}{\hartree\per\bohr}$ at $10^{-12}$, the level of \ac{hdmej}.
In all cases, the deviations are four orders of magnitude below the gradient convergence criterion of the optimizations ($\SI{4.5e-4}{\hartree\per\bohr}$) and more than two orders of magnitude below a very tight criterion of $\num{1e-5}$.

The gradient takes around $2\times$ (\ac{hdmej}) and $3\times$ (\ac{rihdmej}) as long as a single Coulomb build (see Fig.~S13 for examples).

For the geometry optimization, the number of steps of conventional $\matJ$ and \ac{hdmej}, and of \ac{rij} and \ac{rihdmej} are identical for all 70 structures.
For comparison: \ac{rij} and conventional $\matJ$ differ in the number of steps for 17 of these 70 structures due to the density fitting approximation.
The final energies differ at most by $\num{4.8e-8}$ and $\SI{2.2e-7}{\hartree}$ for \ac{hdmej} and \ac{rihdmej}, a factor of $4.5$ or more below the energy convergence criterion of the optimization ($\SI{e-6}{\hartree}$).
For comparison: \ac{rij} and conventional $\matJ$ differ by $\SI{5.6e-4}{\hartree}$ (median) in the final energy.
The final structures differ at most by an \ac{rmsd} of $\num{8.8e-5}$ and $\SI{3.3e-4}{\angstrom}$, and the largest change of a bond length is $\num{6.6e-6}$ and $\SI{9.0e-6}{\angstrom}$.
Deviations on the order of $\tau$ accumulate over the up to 96 optimization steps, but remain well below the displacement convergence criterion (\ac{rms} $\SI{1.2e-3}{\angstrom}$).
They are mainly small rotations around single bonds, along which the energy is effectively flat.
For the two structures with the largest \ac{rmsd}, torsion angles change by up to $\SI{0.03}{\degree}$, whereas no bond length changes by more than $\SI{9.0e-6}{\angstrom}$.

The speedups in \tabref{tab:res:opts} refer to the wall time of the whole optimization, \ie, they include the \ac{xc} part, the diagonalization, and all gradient contributions.
With \ac{hdmej}, the optimizations of the small and medium-sized structures are $2.9\times$ and $3.2\times$ faster than with the conventional $\matJ$ (medians), and those of the four biomolecules $4.3$--$5.0\times$.
\ac{hdmej} is slower than the conventional $\matJ$ for only three structures with two or six atoms (helium dimer, \ce{NaCl}, and a water dimer at a distance of $\SI{100}{\angstrom}$).
With \ac{rihdmej}, the optimizations of the small structures take as long as with \ac{rij} (median $1.0\times$, slower for 29 of 54), those of the medium-sized ones are $1.3\times$ faster, and those of the biomolecules $1.9$--$3.1\times$ faster.
The whole optimization benefits less than the Coulomb part alone.
Summed over the four biomolecules, the Coulomb part of the \ac{scf} is $41\times$ (\ac{hdmej}) and $77\times$ (\ac{rihdmej}) faster than with the respective reference, and the Coulomb gradient around $290\times$ and $92\times$ (see \figref{fig:res:showcase:opt} for vancomycin).
Its share in the wall time thus reduces from \SI{79}{\percent} to \SI{4}{\percent} (conventional $\matJ$ to \ac{hdmej}) and from \SI{58}{\percent} to \SI{2}{\percent} (\ac{rij} to \ac{rihdmej}).
The \ac{xc} part of the \ac{scf} and the gradient then takes \SI{91}{\percent} and \SI{94}{\percent} of the wall time and limits the speedup of the whole optimization.

Overall, \ac{hdmej} and \ac{rihdmej} reproduce the optimizations with the conventional $\matJ$ and \ac{rij} step by step while offering a several-fold speedup.
Final energies and structures agree well within the convergence criteria of the optimizer.
With \ac{hdme}, the Coulomb part accounts for only \SI{2}{\percent} to \SI{4}{\percent} of the overall wall time, and the \ac{xc} part limits the optimizations of these small to medium-sized molecules.

\subsection{Limitations}\label{sec:results:limitations}

For small molecules ($<20$ atoms), the advantage of \ac{hdme} in computational cost is smaller, since the setup overhead is no longer negligible.
For densely packed systems with diffuse auxiliary functions, the auxiliary basis becomes nearly linearly dependent, which is a known issue of density fitting in general.\cite{DomnguezSoria2009,Grajciar2015}
The iterative fit of \ac{rihdmej} then converges more slowly (\secref{sec:theory:ri}), whereas \ac{hdmej} requires no fit and is not affected.
Finally, the accuracy of all methods is controlled by the single tolerance $\tau$, from which the grid spacing, the cutoffs, and the screening thresholds are derived.
These defaults keep all errors below $\tau$ for all tested combinations of structure and basis set in this work; however, they can easily be adjusted if necessary.

\section{Conclusion and Outlook}

In this work, I presented the \acl{hdme} approach, which applies the idea of the classical \acl{pme} to the Coulomb (\ac{hdmej}) and nuclear-electron interaction matrix (\ac{hdmev}).
Besides these, the density-fitting variant \ac{rihdmej} and their nuclear gradients were presented.
These methods are available in the open-source library \texttt{libhdme}.
\ac{hdme} is exact (within the set threshold $\tau$) to the conventional $\matJ$, \ac{rihdme} is exact \wrt\ the reference RI.
Matrix element errors stay below the set tolerance for all tested combinations of structures and basis sets (ranging from $2$ to $\num{15136}$ atoms, $\tau = 10^{-6}$ to $10^{-10}$).
\ac{hdme} is an all-electron approach that requires no pseudopotentials or atom-centered augmentation and maintains the same accuracy for the tested diffuse basis sets.
Energies and gradients are consistent and agree within \SI{9.4e-9}{\hartree\per\bohr} (\ac{hdmej}) and \SI{4.2e-8}{\hartree\per\bohr} (\ac{rihdmej}, $\tau = 10^{-8}$).
Geometry optimizations are identical between the \ac{hdme} and the reference method with final energies within \SI{4.8e-8}{\hartree} and \SI{2.2e-7}{\hartree} of the references.
\ac{hdme} offers linear-scaling increase in computational cost and memory with increasing system size ($\order{N_\mathrm{bf}^{1.01}}$ to $\order{N_\mathrm{bf}^{1.09}}$), tested up to \num{504000} atoms and four million basis functions (\SI{595}{s} for \ac{hdmej}, \SI{380}{s} for \ac{rihdmej}, and \SI{136}{s} for \ac{hdmev} per build on 72 cores).
On a diverse test set, \ac{hdmej} is $7$ to $330\times$ faster than the conventional $\matJ$ build, and faster than all tested density-fitting and multipole methods above 24 atoms (def2-SVP) and 60 atoms (def2-TZVP, def2-QZVP).
\ac{rihdmej} yields another $2$--$6\times$ speedup over \ac{hdmej} (medians for def2-SVP to def2-QZVP), making \ac{rihdmej} the fastest tested method.
At around \num{10000} basis functions, \ac{rihdmej} is $51$--$117\times$ faster than RI-BUPO/J, $17$--$56\times$ faster than Split-RI-J/RI-J, $9$--$19\times$ faster than MARI-J, and around $5\times$ faster than GAPW (with $9$--$11\times$ less memory).
At \num{100000} basis functions, these speedups widen to two to three orders of magnitude over density-fitting and multipole methods.
This speedup directly translates into quantum chemical computations:
optimizations are $4.3$--$5.0\times$ (\ac{hdmej}) and $1.9$ to $3.1\times$ (\ac{rihdmej}) faster for larger biomolecules;
the Coulomb share of the wall time reduces from \SI{79}{\percent} to \SI{4}{\percent}.
The low computational cost of the \ac{hdme} approach for the Coulomb part makes the \ac{xc} integration and diagonalization the time-limiting steps for non-hybrid \ac{dft} computations.

The \ac{hdme} approach can be easily integrated into existing quantum chemistry codes via the C and Python interface of \texttt{libhdme}.
This includes conventional packages like ORCA,\cite{Neese2025ORCA} but can equally well be used for semi-empirical approaches, like within the (simplified) Tamm--Dancoff approximation for time-dependent \ac{dft}.\cite{hirata_Timedependent_1999, grimme_Simplified_2013, Liger2026} 
Furthermore, because \ac{hdmev} already handles external point charges, large-scale \ac{qmmm} electrostatic embedding, implicit solvation models, and \ac{esp} evaluations can be treated within the same framework.

Further speedups can be achieved on both the hardware and algorithmic sides.
Because the short-range kernels and \acp{fft} map directly onto massively parallel hardware, a GPU implementation is likely straightforward and should yield additional speedups.
Within \texttt{libhdme}, further improvements include a preconditioner for densely packed systems with diffuse auxiliary functions and better parallelization of the setup.
With the Coulomb build no longer limiting, overcoming the remaining bottlenecks of non-hybrid \ac{dft} requires accelerating \ac{xc} integration (small to medium systems) and reducing the $\order{N^3}$ diagonalization cost (medium to large systems).
For very large systems, the dense matrix storage also becomes limiting: at \num{140000} basis functions, around \SI{314}{GB} of \SI{352}{GB} are occupied by $\mat{D}$ and $\mat{J}$ alone.
Combining \ac{hdme} with sparse matrix storage and diagonalization-free \ac{scf} solvers is therefore a key direction for future developments.

Several extensions follow naturally from the \ac{hdme} approach.
In the second part of this series,\cite{HDME2} the \ac{hdme} scheme is extended to exact exchange as \ac{hdme}-K and \ac{rihdme}-K.
Second-order nuclear derivatives will make analytic Hessians accessible.
Response and excited-state methods (\eg, coupled-perturbed \ac{scf} and time-dependent \ac{dft}) require only Coulomb builds with perturbed or transition densities and can use \ac{hdmej} and \ac{rihdmej} as presented.
Further one-electron integrals of the Coulomb operator have the same form as $\mat{V}$ and require only a higher Hermite order or a different charge distribution.
Examples are electric fields and field gradients at the nuclei and the interaction with point multipoles in polarizable embedding models.\cite{Sagui2004}
The same is expected for relativistic all-electron calculations, including finite nuclei.\cite{pausch_diss_2022}
Finally, replacing the box-truncated kernel by the periodic Coulomb kernel would yield periodic boundary conditions, as in the classical \ac{pme}.

More generally, \ac{hdme} provides a unified, controllable, and linear-scaling foundation for electrostatics in large-scale molecular electronic-structure theory.

\section*{Data Availability}

The data supporting the findings of this study are available within the article and its Supporting Information.
The source code of \texttt{libhdme} is publicly available at \url{https://github.com/lukaswittmann/libhdme} under the MPL-2.0 license.
The repository also contains the geometries of all structures used in this work with their charges, multiplicities, and sources. 
These can directly be used to reproduce the \ac{hdmej}, \ac{rihdmej}, and \ac{hdmev} results.

\section*{Supporting Information}

Additional derivations and algorithmic details of \ac{hdmej}, \ac{rihdmej}, \ac{hdmev}, and their nuclear derivatives;
default parameters and their calibration;
settings of all programs and the benchmark protocol;
additional interaction energies of the S66$\times$8 and L7 benchmark sets;
scaling with the tolerance and the number of threads;
and the timings and matrix-element errors of all structures.

\section*{Acknowledgment}

\noindent
I express my gratitude to Stefan Grimme for his exceptional support and guidance.
I also thank Amber Pausch for their continued support and encouragement, and for proofreading the manuscript.
I thank Christian Erik Selzer and Tim Schramm for fruitful discussions and for proofreading the manuscript.
I also thank Robin Dahl, Aleksandar Trajkovski, Albert Katbashev, Thomas Froitzheim, and Marvin Friede for fruitful discussions.

I gratefully acknowledge access to the large-memory node provided by Andreas Hansen and to the Marvin cluster hosted by the University of Bonn.
I gratefully acknowledge the support of the Stiftung Stipendien-Fonds des Verbandes der Chemischen Industrie e.V. through its Kekul\'{e} Fellowship.

Disclosure of Delegation to Generative AI: The author declares the use of generative AI in the research and writing process. According to the GAIDeT taxonomy (2025), the following tasks were delegated to GAI tools under full human supervision: Literature search and systematization, Evaluation of the novelty of the research and identification of gaps, Code generation, Code optimization, Validation, Proofreading and editing, Adapting and adjusting emotional tone, Reformatting, Quality assessment, Identification of limitations. The GAI tools used were: Claude Opus 5.5 and Claude Fable 5.2. Responsibility for the final manuscript lies entirely with the author.

\bibliographystyle{achemso}
\bibliography{bibliography}

\end{document}